\documentclass[prb,aps,twocolumn,superscriptaddress,10pt]{revtex4-2}
\usepackage[utf8]{inputenc}
\usepackage[american,]{babel}
\usepackage[T1]{fontenc}
\usepackage[pdftex]{graphicx}  
\usepackage{graphicx,xcolor}
\usepackage{dcolumn}
\usepackage{bm}
\usepackage{dsfont}
\usepackage{bbold}
\usepackage{amsmath,amsthm,amssymb}
\usepackage{bibunits}
\usepackage{hyperref}
\usepackage{balance}
\hypersetup{colorlinks,bookmarksopen,bookmarksnumbered,
    citecolor=blue,
    linkcolor=blue,
    pdfstartview=false,
    urlcolor=blue}
\usepackage{braket}
\usepackage{wrapfig}
\usepackage{mathtools}
\usepackage{float}
\usepackage{tabularx}
\usepackage{soul}

\begin{document}
\title{Long-lived many-body first-detection statistics from Stark localization}

\author{Aldo Coraggio}
\email[Corresponding author: ]{acoraggi@sissa.it}
\affiliation{SISSA---International School for Advanced Studies and INFN, Sezione di Trieste, via Bonomea 265, 34136 Trieste, Italy}

\author{Giovanni Di Fresco}
\affiliation{SISSA---International School for Advanced Studies and INFN, Sezione di Trieste, via Bonomea 265, 34136 Trieste, Italy}

\author{Gabriele Perfetto}
\affiliation{Institut für Theoretische Physik, ETH Zürich, Wolfgang-Pauli-Str. 27, 8093 Zürich, Switzerland}

\author{Andrea Gambassi}
\affiliation{SISSA---International School for Advanced Studies and INFN, Sezione di Trieste, via Bonomea 265, 34136 Trieste, Italy}


\begin{abstract}
The probability of detecting a quantum system in its initial state for the first time in a sequence of stroboscopic measurements is a fundamental quantity in quantum many-body physics and for search processes. It characterizes the degree of
recurrence of the quantum dynamics and, consequently, the ability of a system to explore its Hilbert space. In generic 
ergodic many-body systems,  
memory of the initial state is rapidly lost, the dynamics is transient, and this 
first-return detection probability quickly takes prohibitively small values. 
Here we show that Stark localization, on the contrary, leads to recurrence and enhanced first detection probability at long times as the number of particles in the system increases. To this aim, we consider a chain of fermions in a linear potential subject to stroboscopic measurements 
that probe the first return of the fermions to their initial state. 
The many-body enhancement of the corresponding detection probability originates from the fact that the initial state is quasi-dark to measurement for all times that are not commensurate with the Stark localization period. As a consequence,  
negative outcomes away from integer multiples of this period require negligible post-selection, a feature that can be exploited
for the efficient preparation of coherent many-body states. 
\end{abstract}

\maketitle

\emph{Introduction.---} 
Single-particle quantum walks, in which a particle propagates coherently and ballistically on a lattice, have become experimentally accessible through a variety of platforms, including photonic systems based on coupled optical waveguides
\cite{exp_quantum_walk_1p_1,exp_quantum_walk_1p_2,exp_quantum_walk_1p_3,exp_quantum_walk_1p_4}. 
A fundamental quantity characterizing these dynamics is the first detection return probability (FDRP),
namely, the probability that the particle is detected at its initial site for the first time
after a certain number of unsuccessful measurements done at stroboscopic times
\cite{QuantumWalksTodd2006,grunbaum2013recurrence,dhar2015,Dhar2015-1,friedman2016,friedman2017,thiel2018a,thiel2018_spectral,Yin2019,thiel2020,liu2020,Nonhermitian2020,das2022quantum,yin2023,yin2023a,chatterjee2023quest,Kulkarni2023,yin2024restart,tornow_2,roy_causality_2025,vecchio2026optimal,difresco2026,roy2026phase}. The FDRP 
has recently received significant attention, as it quantifies recurrence 
and it is thus pivotal in quantum search algorithms, where the time needed to locate a given node on a network needs to be minimized \cite{Ambainis2001,BACH2004562,grover,goldstone_search_quantum,renormalization_quantum_walk,tornow_1,tornow_2,tornow_3,optimal_king_2025,king2026time}.

Quantum walks involving more than one particle
have only recently come into 
focus \cite{qwalk_multi_particle_1,qwalk_multi_particle_2,qwalk_multi_particle_3,qwalk_multi_particle_4}. Predictions have been obtained for the detection probability in few-body 
systems \cite{dittel2023,Imparato2024} and in quantum circuits \cite{de2026exact}, and for mean first-detection times \cite{liu2026fractionally}. A common aspect of these 
works
is that they consider protocols in which a single or a few lattice sites are monitored. 
A limiting factor 
in the experimental implementation of first-detection protocols in  
larger, effectively  many-body systems 
is  that 
they necessarily involve nonlocal operations that act on an exponentially large Hilbert space, as shown in Refs.~\cite{Walter_2025,yin2025preparationcatstatesmanybody}. 
However, recent experimental advances have made global monitoring of quantum states possible. In particular, quantum gas microscopy \cite{qmicroscope_1,qmicroscope_2,qmiscroscope_3,qmicroscope_4,qmicroscope_5} enables site-resolved measurements, allowing the reconstruction of the many-body wavefunction.
A more fundamental limitation is due to the fact that FDRP for a generic many-body state in the Hilbert space  
rapidly becomes prohibitively small. 
This
reflects the ergodic nature of generic interacting, nonintegrable quantum many-body systems, in which local observables rapidly lose the dependence on the 
initial state~\cite{d2016quantum,mori2018thermalization}.
Establishing a long-lived FDRP signal in many-body systems therefore remains a challenging theoretical problem with significant experimental consequences.
%
\begin{figure}
    \centering
    \includegraphics[width=1.0\linewidth]{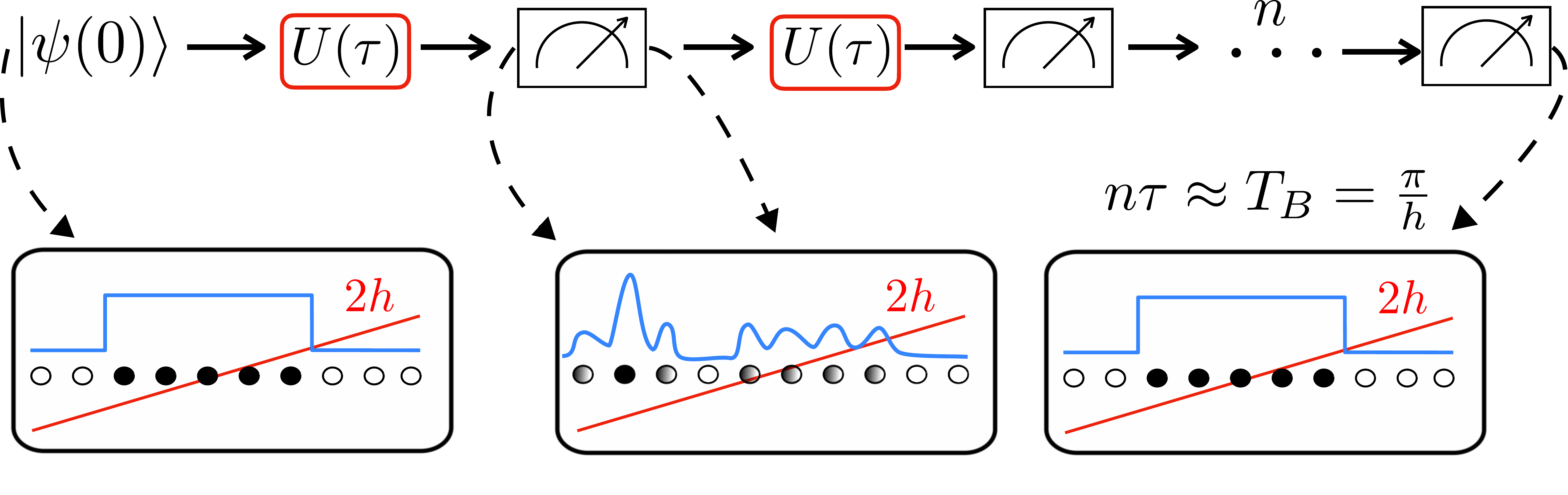}
    \caption{
    \textbf{Many-body first detection statistics via Stark localization}. $N$  fermions on the lattice (black dots are occupied sites, while white ones are empty) are prepared in an initial domain-wall state (in the figure $N=5$ in the bottom left sketch). The fermions are subject to a linear 
    potential of strength $2h$.
    The dynamics consists of  
    interspersed 
    unitary evolution of
    duration $\tau$ (red blocks) and projective measurements (oscilloscope blocks) at stroboscopic times $\tau$, $2\tau$, \ldots $n\tau$. The protocol ends when the system is detected in its initial state $|\psi(0)\rangle$ for the first time. The state $ |\psi(0)\rangle$  is quasi-dark to the measurement for small fields $h$ at times not commensurate with the period $T_B$ of the Bloch oscillations. As a consequence, the many-body state is only weakly affected by the negative outcome of the detections (bottom central sketch) and the first-detection probability takes finite values even at long times $n\tau \approx T_B$ (bottom-right sketch).}
    \label{fig:intro_sketch}
\end{figure}

In this work, 
we address this challenge 
by identifying a general physical mechanism, based on Stark localization, that  
results into
long-lived FDRP statistics in the thermodynamic limit.  
Specifically, we consider $N$ adjacent free fermions in one spatial dimension, subject to a linear confining potential, as sketched in Fig.~\ref{fig:intro_sketch}. 
This system has a discrete energy spectrum and is subject to Stark localization, which periodically restore the initial state \cite{Hartmann_2004,wannier,Tomadin2007,Parra_Murillo_2015}. We study the dynamics in the presence of global measurements at stroboscopic times $\tau$, $2\tau$, \dots $n\tau$. The discrete energy spectrum \cite{qrecurrence_1,qrecurrence_2,qrecurrence_3} renders the many-body walk recurrent in the thermodynamic limit, i.e., the eventual detection of the target state occurs 
with probability one. Accordingly, the FDRP  decays exponentially upon increasing $n$.
For weak confining fields, however, interference effects among the particles make the target
state quasi-dark with respect to the measurements for all times that are not commensurate with the  period $T_B$ of the Bloch oscillations.
As a consequence, the resulting FDRP turns out to be unexpectedly  \textit{enhanced} upon increasing the number $N$ of particles for long times $n\sim T_B/\tau$, $2T_B/\tau$. Away from these times, the stroboscopic protocol incurs into negligible postselection cost and it thus provides an efficient route to preparing coherent superpositions of Wannier eigenstates of the Stark Hamiltonian exploiting measurements on incoherent, spatially localized states only, which are significantly easier to prepare. Although we focus here, for simplicity, on the detection of an initial domain-wall state, sketched in Fig.~\ref{fig:intro_sketch}, our conclusions apply to generic initial states since they are uniquely rooted on Stark localization. This is a fundamental difference compared to many-body quantum scars \cite{Serbyn_2021,Moudgalya_2022,Chandran_2023}, where nonergodic dynamics requires fine-tuned control of the initial state. Our results thus open a general pathway for enhanced first detection in many-body quantum systems.
%
%


\emph{Measurement protocol.---}
We focus here on the FDRP, for which the target state $\ket{\psi_M}$ coincides with the initial one $\ket{\psi_0}$, i.e., $\ket{\psi_M}=\ket{\psi_0}$, see Fig.~\ref{fig:intro_sketch}. We adopt the stroboscopic measurement protocol introduced in Refs.~\cite{grunbaum2013recurrence, dhar2015,Dhar2015-1}. The system evolves unitarily for fixed stroboscopic time $\tau$ until a projective measurement is performed. The unitary propagator is $U(\tau)=\mbox{exp}(-iH\tau)$, with $H$ the system Hamiltonian. The outcome of each measurement is binary, i.e., either the detection to state $\ket{\psi_0}$ is successful or not. 
In the latter case, the wavefunction is projected onto the subspace orthogonal to the target state $\ket{\psi_0}$, in accordance with the Born rule. 
The protocol is then repeated
with a sequence of measurements at times $2\tau, \dots n\tau$ until a successful outcome is obtained. 
The post-selected state after $n-1$ unsuccessful measurements ($n>1$)
then takes the form
\begin{equation}
\ket{\psi(n\tau^-)} = \frac{U(\tau)\left[(\mathbb{1}-\ket{\psi_0}\bra{\psi_0})U(\tau)\right]^{n-1}}{\sqrt{1-P_{n-1}}\dots\sqrt{1-P_1}}\ket{\psi_0},\label{eq:state}
\end{equation}
where $P_n = |\Braket{\psi_0|\psi(n\tau^{-})}|^2$ denotes the probability that the detection occurs for the first time at the $n$-th measurement. Importantly $P_n$ is a conditional probability since it describes a positive detection at time $n\tau$ conditioned to a sequence of negative 
outcomes in all previous measurements at times $\tau$, $2\tau$, \dots $(n-1)\tau$. 

This $P_n$ is crucial for computing the \emph{first-detection probability} $F_n$, i.e., the probability that the system is detected in the state $|\psi_0\rangle$ for the first time at the $n$-th measurement. This corresponds to the sequence of outcomes ``no, $\dots$, no, yes'' and it is thus given by 
\begin{equation}
F_n = (1-P_1)\cdots(1-P_{n-1})P_n.
\label{eq:Fn}
\end{equation}
The calculation of $F_n$ in Eq.~\eqref{eq:Fn} can be simplified by introducing the unnormalized state~\cite{dhar2015,Dhar2015-1,friedman2017}
\begin{equation}
\ket{\theta_n} = U(\tau)\left[(\mathbb{1}-\ket{\psi_0}\bra{\psi_0})U(\tau)\right]^{n-1}\ket{\psi_0}\,,
\end{equation}
from which Eqs.~\eqref{eq:state} and \eqref{eq:Fn} immediately give $F_n=|\phi_n|^2$, where $\phi_n = \Braket{\psi_0|\theta_n}$ is
the so-called first-detection amplitude.
To compute it, we consider its generating function $\hat{\phi}(z)$, i.e., the discrete-Laplace transform
\begin{equation}
\hat{\phi}(z) = \sum_{n=1}^{\infty} z^n \phi_n,
\label{eq:generating_function}
\end{equation}
with $z\in{\mathbb C}$.
The first-detection amplitude $\phi_n$ is obtained through a series expansion in the counting variable $z$ or by integration in the complex plane, as detailed in the Supplemental Material \cite{supplementary} and in Refs.~\cite{friedman2016,friedman2017,thiel2018a,thiel2018_spectral,thiel2020,roy_causality_2025,Walter_2025}. 

\emph{The model.---} 
We consider 
fermions
evolving with 
the Wannier–Stark Hamiltonian \cite{Hartmann_2004,wannier}
\begin{equation}
H = -g \sum_{j=-\infty}^{+\infty} \left( c_j^\dagger c_{j+1} + \mathrm{h.c.} \right) + 2h \sum_{j=-\infty}^{+\infty} j c_j^\dagger c_j\,,
\label{eq:Wannier_stark_Ham}
\end{equation}
which
hop with amplitude $g$ on a one-dimensional lattice, in the presence of a linear potential of strength $2h$~\footnote{The spatial reflection $c_j\to c_{-j}$ maps $h$ into $-h$. The two signs of the field are therefore equivalent, and we assume $h>0$ without loss of generality.}. Here, $j$ labels the lattice site, the thermodynamic limit of an infinite chain is considered and $c_j$ ($c_j^{\dagger}$) denotes fermionic annihilation (creation) operators at site $j$, which obey canonical anticommutation relations $\{c_j,c_{j'}^{\dagger}\}=\delta_{j,j'}$. This Hamiltonian can be diagonalized via the transformation~\cite{Hartmann_2004}
\begin{equation}
b_k = \sum_{l \in \mathbb{Z}} J_{l-k}(\ell) c_l, \quad\mbox{with}\quad
H =  \sum_{k \in \mathbb{Z}} E_k  b_k^\dagger b_k,
\label{eq:stark_spectrum}
\end{equation}
where $J_k$ are Bessel functions of the first kind~\cite{NIST:DLMF}. The operators $b_k^{\dagger}$ thus creates a fermion with energy $E_k=2h k$ in a Wannier state $\ket{\Psi_k}=b_k^{\dagger}\ket{\emptyset}$ that is localized around site $k$. More precisely, the wavefunction $J_{k-l}(\ell)$ is mostly localized in $|k-l|<\ell$, where $\ell=g/h$. 
The latter thus quantifies the single-particle localization length induced by the Stark potential (in units of the lattice spacing). The energy spectrum in Eq.~\eqref{eq:stark_spectrum} crucially consists of discrete and equispaced levels. This property remains valid even in the thermodinamic limit and renders the dynamics periodic with Bloch period $T_B = \pi/h$.

We consider here 
as initial and target state a domain wall $\ket{\dots \circ_{-1}\circ_0 \bullet_1 \bullet_2 \dots \bullet_N \circ_{N+1} \circ_{N+2}  \dots}=\prod_{j=1}^N c_j^\dagger\ket{\emptyset}$ 
of $N$ consecutive fermions localized at the center of the chain, see Fig.~\ref{fig:intro_sketch}. 
This state exhibits an initially inhomogeneous density profile that is rapidly smoothed out by ballistic transport \cite{freehd0,krapivsky2018,freehd6,freehd7,Viti_2016,freehd8,freehd9,freehd10,freehd11} for $h=0$, making the FDRP extremely small at long times \cite{Walter_2025}. 
We now demonstrate that the Stark potential qualitatively changes this picture by giving rise to a finite long-time FDRP.
%
%
\begin{figure}[t]
\centering
\includegraphics[width=0.75\columnwidth]{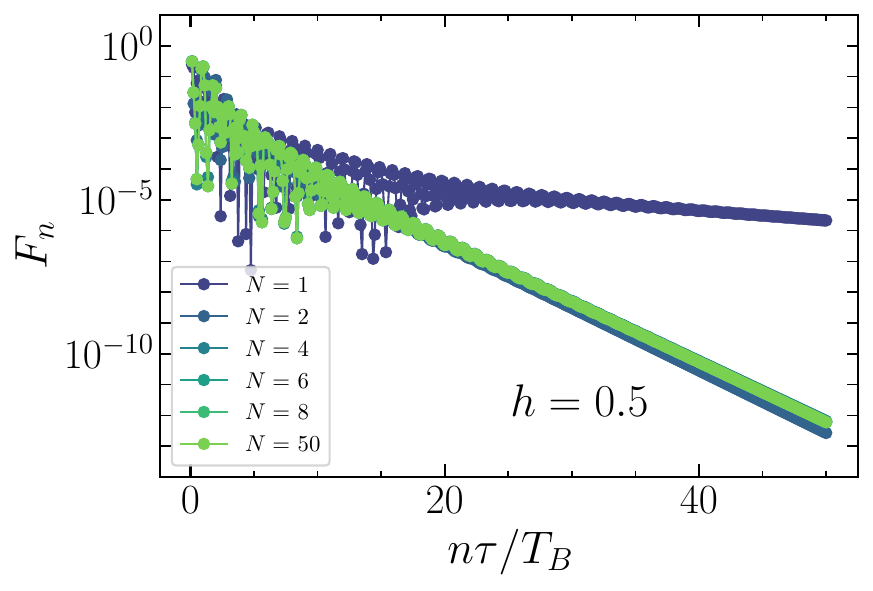}\hfill
\caption{\textbf{Exponential decay of first-detection probability with Stark potential}. Log-linear plot of $F_n$ as a function of $n$ for an increasing number $N$ of fermions. In the figure, we set $h=0.5$, $g=1$, and $\tau=T_B/8$.
}
\label{fig:2}
\end{figure}

\emph{Recurrence and exponential decay.}---The FDRP can be computed based on the knowledge of 
the measurement-free Loschmidt amplitude $\mathcal{L}(t)=\Braket{\psi_0|U(t)|\psi_0}$. For the initial state discussed above we find $\mathcal{L}(t) = \det\left[J_{x-y}(\omega_t)\right]_{x,y=1}^{N}$, with $\omega_t=2\ell \sin(ht)$, similarly to the case $h=0$ \cite{krapivsky2018, Viti_2016}, in agreement with numerical simulations of the fermionic Gaussian state on a finite chain~\cite{Surace2022,golub2013matrix, supplementary}.
In the limit $N\to\infty$, when the initial state consists of two domain walls
at the edges of the fermionic block, 
one finds
$\mathcal{L}(t)=\mbox{exp}(-\omega_t^{2}/4)$ \cite{supplementary}.
When measurements are performed at unit fractions of the period, i.e., $\tau=T_B/m$, with $m\in \mathbb{N}^+$, the generating function in Eq.~\eqref{eq:generating_function} can be expressed as \cite{supplementary}
\begin{equation}
\hat\phi(z)=\frac{\sum_{k=1}^{m} z^{k} \mathcal{L}(k\tau)}{1-z^m+ \sum_{k=1}^{m} z^{k}\mathcal{L}(k\tau)}\,.
\label{eq:phizmper}
\end{equation}
This is a rational function of $z$ and therefore admits only poles as singularities. The long-time behavior of the detection amplitude $\phi_n$ is governed by the pole $z^*$ closest to the origin, leading to $\phi_n \sim (z^*)^{-n}$ for $n\gg 1$. This exponential decay is shown in Fig.~\ref{fig:2} and marks a crucial difference from the ergodic case $h=0$, where the particles are ballistically transported. In the latter, indeed,  the spectrum forms a continuous band in the thermodynamic limit and  $\hat\phi(z)$ develops branch-cut singularities,
leading to algebraic decay of $\phi_n$ as a function of $n$ \cite{Walter_2025}. 
In addition, we observe that the Stark localization makes the quantum dynamics recurrent in the thermodynamic limit. Recurrence is quantified by computing the total detection probability $P_{\infty}=\sum_{n=1}^{\infty}F_n$, which attains unity value for a recurrent walk. This result is 
again in contrast with the transient behavior of quantum walks, where $P_{\infty}<1$ in the absence of confining potential \cite{friedman2016,friedman2017,thiel2018a,thiel2018_spectral}. It is crucial to highlight that recurrence is ultimately caused by persistence of a discrete spectrum in the thermodynamic limit, consistently with the quantum recurrence theorem \cite{qrecurrence_1,qrecurrence_2,qrecurrence_3,grunbaum2013recurrence}, and it thus inherently reflects the nonergodic nature of the Stark dynamics. Recurrence persists also when $\tau$ is incommensurate with $T_B$, 
albeit $F_n$ decays approximately as $n^{-2}$, rather than exponentially~\cite{supplementary}. Although these features are insensitive to the value of $h\neq 0$, we now show that the behavior on the time scale of the Bloch period is considerably richer.
\begin{figure*}
\includegraphics[width=0.246\textwidth]{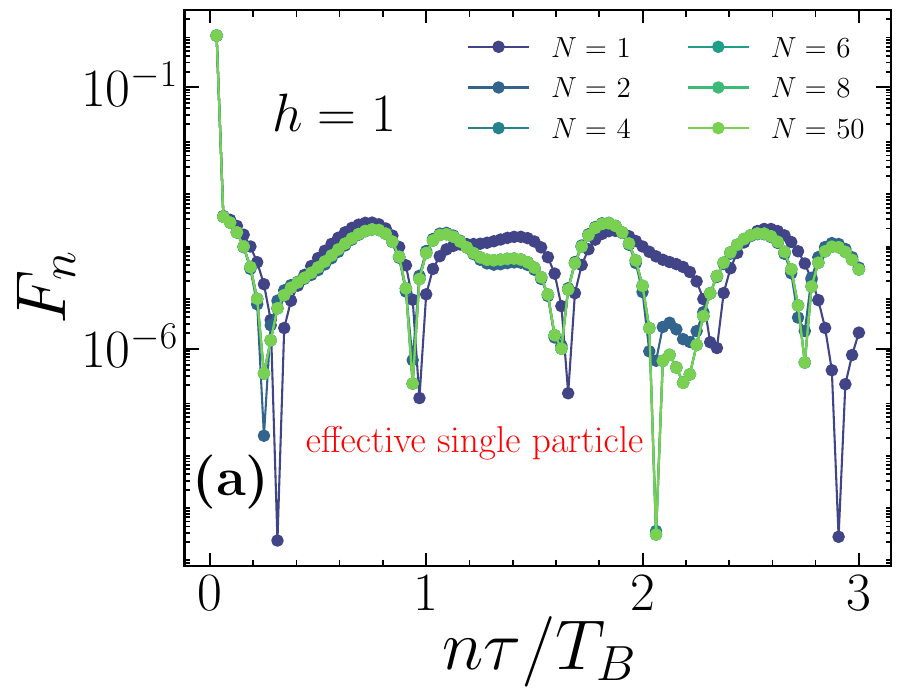}\hfill
\includegraphics[width=0.246\textwidth]{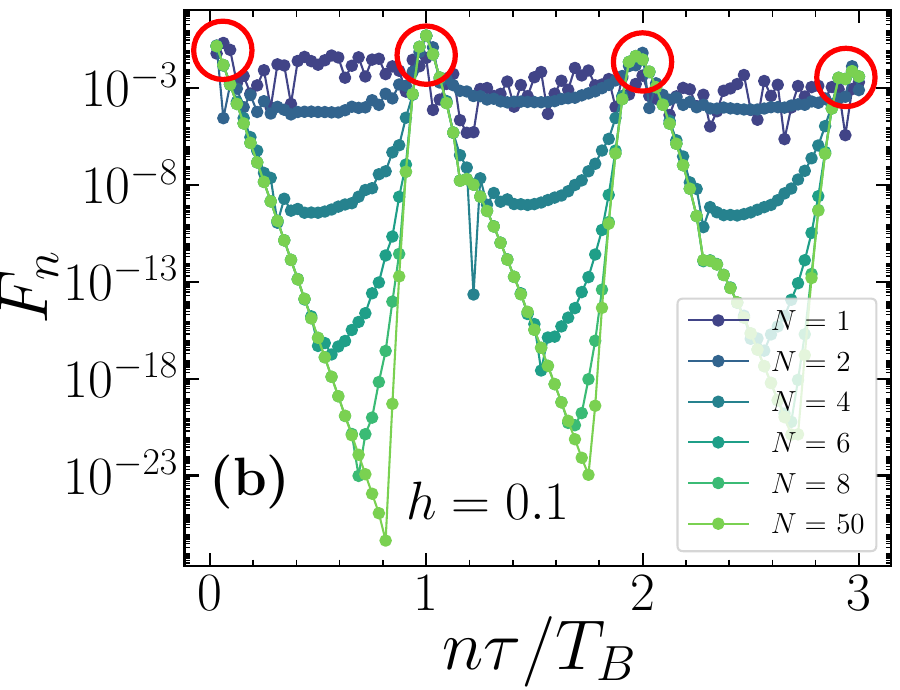}
\includegraphics[width=0.246\textwidth]{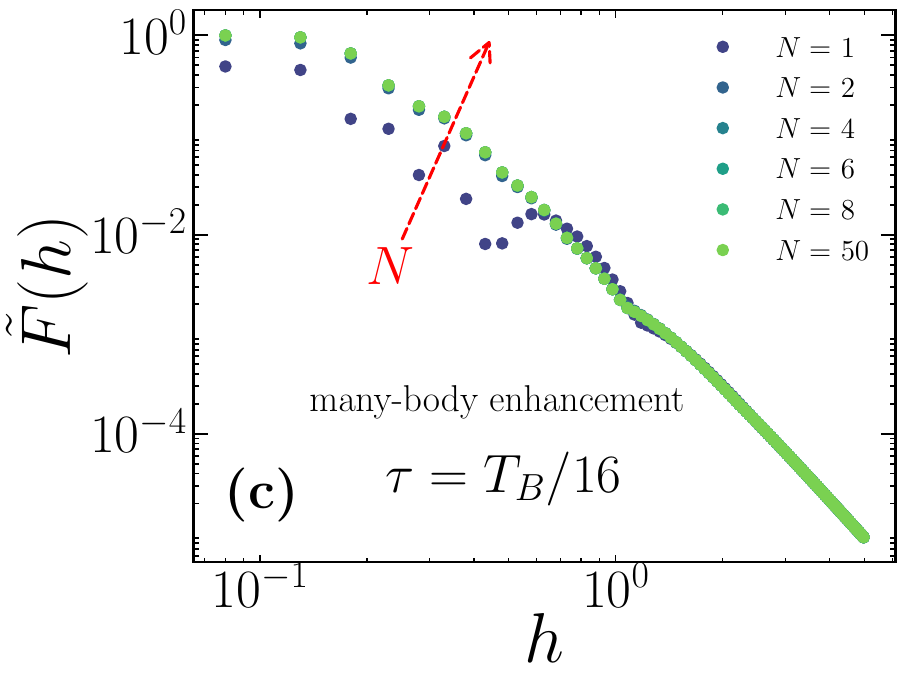}
\includegraphics[width=0.246\textwidth]{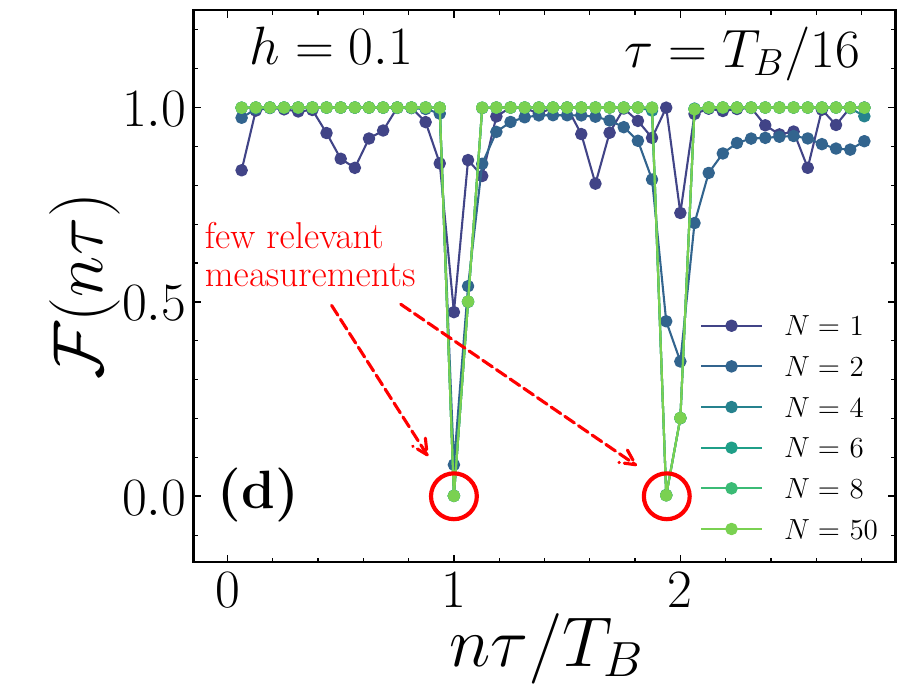}  
\caption{
\textbf{Measurement back-action and many-body enhancement of the return probability.}
(a) Log-linear plot of $F_n$ as a function of $n\tau/T_B$ in the strong-field regime $h=1$, with $\tau=T_B/32$. No qualitative dependence on $N$ is observed for values ranging between 1 and 50.
(b) Same as in panel (a) but  for weak field $h=0.1$
the FDRP features marked
revivals at long times $n \tau$ integer multiples of the Bloch period $T_B$. Such revivals, highlighted by the red circles, are enhanced upon increasing $N$. (c) Log-linear plot of the maximum first-detection probability $\tilde{F}(h)$ within a window of seven consecutive measurements around $n\tau \approx T_B$, shown as a function of the field strength $h$. The finite window is used because the maximum does not necessarily occur exactly at $n\tau=T_B$. The interval between measurements is $\tau=T_B/16$, but the phenomenon described here does not depend sensitively on the choice of $\tau$. In the weak-field regime, $\tilde{F}(h)$ grows upon increasing $N$. (d) Fidelity $\mathcal{F}(n\tau)$ in Eq.~\eqref{eq:fidelity_pre_post} between the state immediately before and after the $n$-th  measurement, shown as a function of 
$n$ for $h=0.1$ and $\tau=T_B/16$. As $N$ increases, deviations from unity become increasingly confined to narrow regions around integer multiples of the Bloch period $T_B$. In all the panels, we set $g=1$.}
\label{fig:3}
\end{figure*}

\emph{Many-body enhancement of return probability}--- Figure~\ref{fig:3}(a), shows the FDRP $F_n$ as a function of $n$ for strong field $h\gtrsim g$. One sees that $F_n$ weakly depends on the particle number $N$, as the various curves nearly coincide. For such strong fields, in fact, the particles perform independent Bloch oscillations around their initial position. Since the amplitude $\ell$ of these oscillations is small, there is very weak interference between single-body wavefuntions and hence no significant many-body effect~\cite{confinement_1,confinement_2,PhysRevLett.129.120601, PhysRevB.107.024306,supplementary}. The FDRP is dominated by the first few measurements, where it takes significant values, while at long times it becomes negligible. 

Figure~\ref{fig:3}(b), instead, shows the FDRP $F_n$ as a function of $n$ for weak fields $h \lesssim g$. In this case, one  observes a marked dependence on the particle number: as $N$ increases, $F_n$ increasingly reflects the underlying periodicity of the Bloch oscillations. In particular, $F_n$ exhibits a sequence of decays to very small values punctuated by revivals which occur at integer multiples of the Bloch period, i.e., for $n \simeq T_B/\tau, 2T_B/\tau, \dots$. Surprisingly, the value of $F_n$ 
at $n\approx T_B/\tau$ increases upon increasing the number $N$ of fermions, as shown in Fig.~\ref{fig:3}(c). 
This behavior can be understood by analyzing the effect  of repeated measurements on the many-body state. We consider the fidelity $\mathcal{F}(n\tau)$ between the state $\ket{\psi(n\tau^-)}$ immediately before the $n$-th measurement and the state $\ket{\psi(n\tau^+)}$ immediately after.
From Eq.~\eqref{eq:state}, it can be expressed as
\begin{equation}
\mathcal{F}(n\tau)= \left\vert \braket{\psi(n\tau^{-})|\psi(n\tau^+)}\right\vert^2=1-P_n,
\label{eq:fidelity_pre_post}
\end{equation}
in terms of $P_n$.
This quantity is equal to the probability of obtaining a null measurement outcome at step $n$, conditioned on all previous null outcomes. It thus quantifies the postselection cost of the first-detection protocol: the closer $\mathcal{F}(n\tau)$ is to unity, the smaller the postselection needed to implement the protocol. 
As shown in Fig.~\ref{fig:3}(d), in the presence of a weak field,  $\mathcal{F}(n\tau)$ remains close to one for almost all measurements --- especially upon increasing the number $N$ of fermions, --- except for those occurring at times $n\tau$ in the vicinity of multiples of $T_B$. 
This indicates that, away from these special times, the measurement has a negligible effect on the system dynamics and the required postselection is weak.  
The physical origin of this behavior is the increasing many-body orthogonality between the time-evolved state and the initial configuration. In the weak-field regime, each single-particle wave function delocalizes, spreading 
over several lattice sites, and the overlap of the corresponding many-body wavefunction with the initial domain-wall state is strongly suppressed as the number of fermions increases. The initial state therefore becomes increasingly quasi-dark to measurements performed away from integer multiples of the Bloch period.
Accordingly,  the FDRP increases when the system is strobed close to the recurrence period of the unitary dynamics $n\tau=T_B$, when the initial state is almost entirely bright. 
We conclude that the interplay between many-body Stark localization and projective measurements enhances many-body FDRP for long times.

\emph{State preparation via postselection---}
The enhanced survival probability identified in the weak-field regime in Figs.~\ref{fig:3}(c) and \ref{fig:3}(d) implies that the post-selected measurement trajectory 
does not bear postselection cost as long as $n\tau \neq T_B$, making this protocol well suited for state engineering. In particular, we now show that states possessing quantum coherence in space can be prepared via projective measurements on spatially incoherent states. 

The underlying mechanism relies on the emergence of \emph{dark states}, i.e., states that are never detected during the measurement process. By definition \cite{PhysRevResearch.4.023129,thiel2020,yin2025preparationcatstatesmanybody}, a dark state $\ket{\phi}$ is an eigenstate of the operator $(1-\ket{\psi_M}\bra{\psi_M})U(\tau)$ with eigenvalue of modulus one. 
Accordingly, the state $\ket{\phi}$ is invariant under post-selection of the ``no-click'' outcome so that after a sufficient number of postselected measurements the dynamics is projected onto such a dark state. The latter arises when the spectrum of the stroboscopic evolution operator $U(\tau)$ features degeneracies \cite{supplementary}.
Namely, two (non-degenerate) eigenstates of the Hamiltonian $H$ with energies $E_i$ and $E_j$ lead to a degeneracy in the spectrum of $U(\tau)$ if 
\begin{equation}
e^{i E_i \tau}=e^{i E_j \tau}, \quad \mbox{i.e.,} \quad     (E_i - E_j)\tau = 2\pi n,
\label{eq:resonance_condition}
\end{equation}
where $n$ is an integer number.
For the case $N=1$ of a single particle, this degeneracy condition 
can be simply worked out from the knowledge of the Stark spectrum in Eq.~\eqref{eq:stark_spectrum}, where $E_i - E_j = 2h(i-j)$.  
Accordingly, Eq.~\eqref{eq:resonance_condition} is satisfied whenever 
$\tau = T_B n/(i-j)$. Upon strobing the system at unit fractions of the Bloch oscillation period $\tau=T_B/m$, one thus has
that the single-particle states localized around sites $i$ and $j$ which are spatially separated by a distance $i-j=n m$  multiple of $m$ are actually degenerate. 

\begin{figure}[t]
\includegraphics[width=0.494\columnwidth]{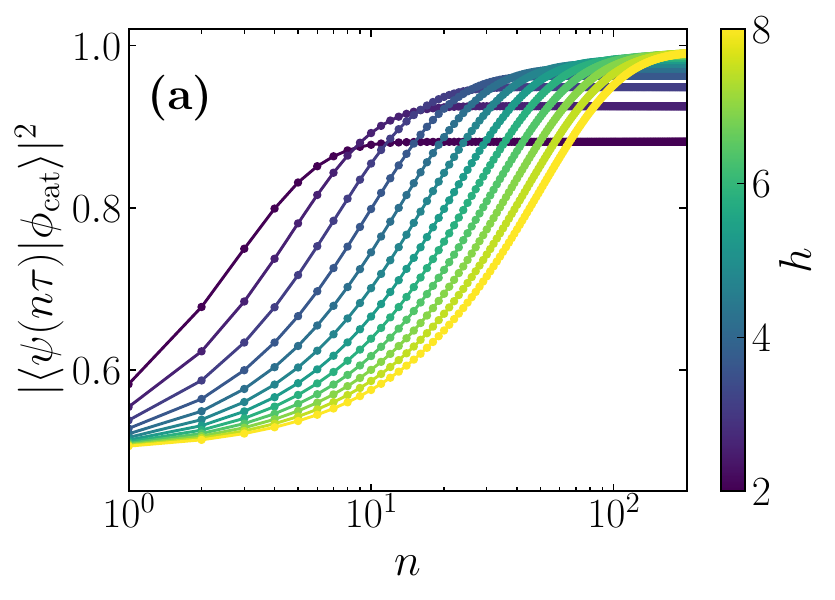} 
\includegraphics[width=0.494\columnwidth]{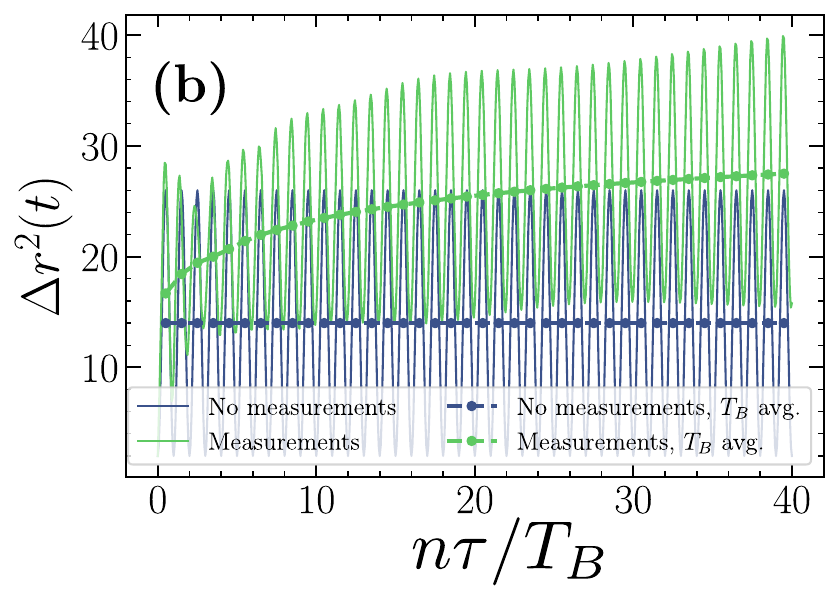} 
\caption{\textbf{State preparation and delocalization via postselection.} (a) Plot of the fidelity $|\Braket{\phi_{\mathrm{cat}}|\psi(n\tau^+)}|^2$ as a function of the measurement discrete time $n$ for increasing values of $h$ represented by the colorbar and $\tau=T_B/2=\pi/(2h)$. For increasing $h$, the stationary fidelity increases at the cost of a slower convergence speed. 
(b) Time evolution of the second moment $\Delta r^2(n\tau^+)$  of the fermionic density in Eq.~\eqref{eq:second_moment} for $N=3$ particles, $h=0.5$ and $\tau=T_B/16$. Solid lines show the value of $\Delta r^2(n\tau^+)$ immediately after each measurement, while the circles indicate the corresponding average value over one Bloch oscillation period. The growth of $\Delta r^2(n\tau^+)$ shows that repeated postselected negative measurements enhance delocalization of the state. In this figure we set $g=1$.
}
\label{fig:4}
\end{figure}

As an example, let us suppose we want to prepare the spatially-coherent state
\begin{equation}
    \ket{\phi_{\mathrm{cat}}}
    = \frac{\ket{\Psi_{-1}} + \ket{\Psi_{+1}}}{\sqrt{2}},
    \label{eq:catstate}
\end{equation}
which is a dark state for $m=2$ upon measuring the presence of the particle
on site $0$, i.e., upon detection at $\ket{\psi_M}=c_0^{\dagger}\ket{\emptyset}$,  with 
$\braket{\psi_M|\phi_{\mathrm{cat}}}=0$ \cite{supplementary}. We initialize the dynamics on site $1$: $\ket{\psi_0}= c^\dagger_1\ket{\emptyset}$. The initial state must, indeed, have a nonvanishing overlap with the target state in Eq.~\eqref{eq:catstate}. 
Figure~\ref{fig:4}(a) shows that repeated measurements progressively drive the
system toward $\ket{\phi_{\mathrm{cat}}}$. The fidelity 
reaches a plateau that approaches 
one as the longitudinal field grows: $1-\mathcal{F}_\infty \simeq g^{2}/2h^{2}$. The residual infidelity is not a transient, but it is determined by the contribution of other dark states determined by the states $\ket{\Psi_k}$ ($|k|\geq 2$) that are degenerate according to Eq.~\eqref{eq:resonance_condition}. The contribution of such eigenstates is weighted by the overlap with the initial state $\ket{\psi_0}$ and is thus suppressed as $h$ increases.
The approach to the plateau is governed by the return
amplitude of the measured site, giving a rate per measurement
$\gamma = -2\ln J_0(2g/h) \simeq 2g^{2}/h^{2}$ and a cost $n_\epsilon \simeq \gamma^{-1}\ln(1/\epsilon)$ to come within $\epsilon$ of the plateau \cite{supplementary}. The longitudinal field $h$ thus represents the tuning knob controlling the trade-off between fidelity and speed of convergence of the state-preparation protocol. %

\emph{Delocalization via postselection.}--- 
The measurement protocol leads to the  quantum state in Eq.~\eqref{eq:catstate} which is delocalized compared to the initial state $\ket{\psi_0}$, which is entirely localized on site $1$.
%
In order to assess the robustness of this feature in the many-body case $N>1$, we quantify spatial delocalization of the many-fermion wave function by considering the moments of the fermionic particle density $n_j(t)=\bra{\psi(t)}\hat c_j^\dagger \hat c_j\ket{\psi(t)}$ at site $j$. This provides a direct generalization of the single-particle diagnostic introduced in Ref.~\cite{PhysRevB.107.174203} to our many-body setup, and it is closely related to  
mean-square-displacement measures, which are commonly used to characterize the spreading of fermionic density distributions~\cite{Scherg2018PRL,BarLev2017EPL,Resta1999PRL}. Accordingly, we define $r_q(t)=\sum_j j^q n_j(t)$, with integer $q$. In the cases considered below, the density profile is centered at the origin, so that $r_1(t)=0$. The spatial width of the distribution is therefore characterized by the unnormalized second moment
\begin{equation}
   \Delta r^2(t)=r_2(t)
   =\sum_j j^2 n_j(t).
\label{eq:second_moment}
\end{equation}
If the state returns to this initial product state after one period $T_B$, then $\Delta r^2(T_B)=\Delta r^2(0)$. In Fig.~\ref{fig:4}(b)  we show that, on the contrary, in the presence of measurements, the mean-squared displacement $\Delta r^2(t)$ (averaged over one Bloch period) grows monotonically and eventually saturates  as a function of time. This confirms that global monitoring and postselection lead to delocalization in comparison to the initial state and spreading of quantum coherence across multiple sites. The measurement protocol thus allows to prepare and manipulate complex many-body states solely on the basis of projective measurements onto localized and product states.
%
%


\emph{Conclusions.---}
We established many-body Stark localization as a general mechanism to induce enhanced long-time first-detection statistics in many-body quantum systems. 
In the weak-field  
regime, the measurement back-action perturbs weakly
the system over most of the evolution, allowing quantum coherence to be preserved across multiple measurements. 
This leads to enhanced revivals of the return probability at times which are integer multiples of the localization period. We have then shown that the ensuing measurement protocol can be exploited for the preparation of coherent states with low postselection burden. Our study thus establishes Stark localization as a robust tool for extending first-detection statistics from quantum walks to many-body systems, enabling reliable detection even at long times and making such protocols experimentally accessible on state-of-the-art cold-atom platforms \cite{qmicroscope_1,qmicroscope_2,qmiscroscope_3,qmicroscope_4,qmicroscope_5}. 

\emph{Data availability statement.---}
The data supporting the findings of this article are available from the authors upon reasonable request.

\emph{Acknowledgements.---} AC thanks Sandro Wimberger for stimulating comments and insights.
During the preparation of this manuscript, the authors have made use of AI-based language
models to improve the clarity of parts of the text and to support the writing of numerical
codes. All AI-assisted material was reviewed by the authors, who retain full responsibility for the manuscript. G.P. acknowledges funding from the Swiss National Science
Foundation (SNSF) through Grant No. 10005336.
\bibliography{biblio}
\bibliographystyle{apsrev4-2}

\newpage
\setcounter{equation}{0}
\setcounter{figure}{0}
\setcounter{table}{0}

\onecolumngrid
\newpage

\setcounter{page}{1}

\setcounter{secnumdepth}{3}
\pagestyle{plain}

\makeatletter
\renewcommand{\theequation}{S\arabic{equation}}
\renewcommand{\thefigure}{S\arabic{figure}}

\ltx@footnote@pop
\let\set@footnotewidth\set@footnotewidth@one
\let\compose@footnotes\compose@footnotes@one
\setcounter{footnote}{0}

\renewcommand{\theHequation}{S\arabic{equation}}
\renewcommand{\theHfigure}{S\arabic{figure}}
\renewcommand{\bibnumfmt}[1]{[S#1]}
\renewcommand{\citenumfont}[1]{S#1}
\begin{bibunit}[apsrev4-2]
\newcommand{\mteq}[1]{Eq.~(#1) of the main text}

\onecolumngrid

\begin{center}
{\Large SUPPLEMENTAL MATERIAL}
\end{center}
\begin{center}
\vspace{0.8cm}
{\Large Long-lived many-body first-detection statistics from Stark localization}
\end{center}
\begin{center}
Aldo Coraggio$^{1}$, Giovanni Di Fresco$^{1}$, Gabriele Perfetto$^{2}$, and Andrea Gambassi$^{1}$
\end{center}
\begin{center}
$^1${\em SISSA-International School for Advanced Studies and INFN, Sezione di Trieste, via Bonomea 265, 34136 Trieste, Italy}\\
$^2${\em Institut für Theoretische Physik, ETH Zürich, Wolfgang-Pauli-Str. 27, 8093 Zürich, Switzerland}\\
\end{center}

\section*{Overview of the Supplemental Material}
\label{sec:overview}

\noindent This Supplemental Material provides the analytical derivations and numerical details supporting the results presented in the main text. 

In Sec.~\ref{sec:Loschmidt}, we derive the exact expression of the many-body Loschmidt amplitude for an initial state where $N$ fermions occupy consecutive lattice sites.  
In particular, we show that the many-body return amplitude can be written as a determinant of single-particle transition amplitudes. We also discuss its large-$N$ limit and its relation to the corresponding zero-field result. 

In Sec.~\ref{sec:generating}, we introduce the generating-function formalism for the first-detection probability amplitudes. We first analyze the single-particle problem for a particle initially localized at an arbitrary site and detected at the origin.  
We then extend the analysis to the many-body problem, where the generating function is expressed in terms of the many-body Loschmidt amplitude. In both cases,  we show that probing times commensurate with the Bloch period $T_B$ lead to a rational generating function and, consequently, to an exponential long-time decay of the first-detection probability. 

In Sec.~\ref{sec:crossover}, we investigate the crossover from many-particle to effectively single-particle behavior. We analyze the equal-time correlation matrix and show that, in the strong-field regime, off-diagonal correlations between different lattice sites are suppressed by Stark localization. As a result, the first-detection dynamics becomes weakly dependent on the number of particles. At weaker fields, spatial correlations become appreciable and genuinely many-body effects emerge. 

In Sec.~\ref{sec:cat}, we discuss the preparation of measurement-induced spatially coherent states. We characterize the dark subspace generated by repeated projective measurements and explain how degeneracies in the quasi-energy spectrum arise at resonant probing times. We then show how these degeneracies can be exploited to prepare coherent superpositions of spatially coherent Wannier--Stark states. 

In Sec.~\ref{sec:numerical}, we describe the numerical methods used to verify the analytical results. We represent the many-body state as a fermionic Gaussian state, evolve its occupied single-particle states, and compute the Loschmidt amplitude as the determinant of the corresponding overlap matrix. The state conditioned on a sequence of null measurements, needed for the state-preparation protocol, is instead obtained by exact diagonalization at fixed particle number, since for $N>1$ a null measurement turns a Gaussian state into a non-Gaussian one.

In Sec.~\ref{sec:irrational}, we consider probing times $\tau$ incommensurate with the Bloch period $T_B$. We show that the detection of the initial state is still certain but the mean number of attempts diverges, which rules out the exponential decay found at commensurate probing times; numerically, $F_n$ approximately as $n^{-2}$, with oscillations around the value $2$ of the decay exponent being visible.

\section{Many-body Loschmidt echo}
\label{sec:Loschmidt}
We consider the Wannier--Stark Hamiltonian, which we report here for convenience
\begin{equation}
  H = -g \sum_{j=-\infty}^{\infty} \left( c_j^\dagger c_{j+1} + \mathrm{h.c.} \right)
      + 2h \sum_{j=-\infty}^{\infty} j\, c_j^\dagger c_j,
  \label{eq:ham}
\end{equation}
with analogous notation as that introduced in Eq.~(5) of main
text. In this section, we derive an analytic expression for the Loschmidt echo of a two-domain-wall state in the Stark Hamiltonian. 
The Stark Hamiltonian is diagonalized by the unitary transformation
\begin{equation}
  b_k=\sum_{l\in\mathbb{Z}} J_{l-k}(\ell)\,c_l\,, \qquad c_x=\sum_{k\in \mathbb{Z}}J_{x-k}(\ell)b_k,
  \qquad
  H=\sum_{k\in\mathbb{Z}}E_k\,b_k^\dagger b_k\,,
  \qquad
  E_k=2hk\,,
  \qquad
  \ell=\frac{g}{h}\,.
  \label{eq:defbop}
\end{equation}
The Heisenberg time evolution of the operators $b_k$ is given by 
\begin{equation}
    b_k(t)=b_k(0)e^{-i2hkt}.
\label{eq:heisenberg_b}
\end{equation}
Using the Bessel identity \cite{NIST:DLMF}
\begin{equation}
  \sum_{k=-\infty}^{+\infty}J_{x-k}(\ell)J_{y-k}(\ell)\,e^{-2ihkt}
  =e^{-i(x+y)ht}\,i^{\,x-y}\,J_{x-y}(\omega_t)\,,
  \qquad
  \omega_t=2\ell\sin(ht)\,,
  \label{eq:besselid}
\end{equation}
and Eqs.~\eqref{eq:defbop} and \eqref{eq:heisenberg_b}, one obtains the time evolved operators
\begin{equation}
  c_x(t)=e^{iHt}c_x e^{-iHt}=\sum_{k\in\mathbb{Z}}J_{x-k}(\ell)\,e^{-2ihkt}\,b_k
        =\sum_{y\in\mathbb{Z}}A(x,y,t)\,c_y\,,
  \qquad
  A(x,y,t)=e^{-i(x+y)ht}\,i^{\,x-y}\,J_{x-y}(\omega_t)\,,
  \label{eq:Aker}
\end{equation}
\begin{equation}
  c^\dagger_x(t)=\sum_{y\in\mathbb{Z}}A^*(x,y,t)\,c^\dagger_y\,.
\end{equation}
We are interested in computing the Loschmidt amplitude $\mathcal{L}(t)=\braket{\psi_0|\psi(t)}$, i.e., the return probability amplitude to the initial state $\ket{\psi_0}$, where the latter consists of $N$ fermions occupying consecutive lattice sites labeled by $x=1,\dots,N$
\begin{equation}
\ket{\psi_0}=\prod_{j=1}^Nc^\dagger_j\ket{\emptyset}\,.
\label{eq:initial_state}
\end{equation}
The state at time $t$ is
\begin{equation}
    \ket{\psi(t)}=e^{-iHt}\prod_{j=1}^Nc^\dagger_j\ket{\emptyset}= \left(\prod_{j=1}^N e^{-iHt} c^\dagger_je^{iHt}\right) e^{-iHt}\ket{\emptyset}= \prod_{j=1}^Nc^\dagger_j(-t)\ket{\emptyset},
\end{equation}
while the Loschmidt amplitude accordingly reads as
\begin{equation}
\begin{split}    
    \braket{\psi_0 |\psi(t)}&=\bra{\emptyset} c_N \cdots c_1 \left(\sum_{y_1=-\infty}^{+\infty} A(1,y_1, t) c_{y_1}^{\dagger}\right)\cdots \left(\sum_{y_N=-\infty}^{+\infty} A(N,y_N, t)c_{y_N}^\dagger\right)\ket{\emptyset}=  \\ 
    &=\sum_{y_1,\dots,y_N=-\infty}^{\infty}A(1, y_1,t)\cdots A(N, y_N,t)\bra{\emptyset}c_N \cdots c_1 c^\dagger_{y_1}\dots c^\dagger_{y_N} \ket{\emptyset}\,.
\end{split}
\end{equation}
The only non-zero terms are those in which $(y_1,\dots, y_N)$ is a permutation of $(1,\dots,N)$. Moreover 
\begin{equation}
    \bra{\emptyset}c_N\cdots c_1 c^\dagger_{y_1}\cdots c^\dagger_{y_N} \ket{\emptyset}=\sigma(y_1,\dots,y_N)
\end{equation}
is just the sign $\sigma(y_1,\dots,y_N)$ of the permutation $(y_1,\dots,y_N)$, due to the fermionic nature of the operators. We conclude that the Loschmidt amplitude is
\begin{equation}
    \mathcal{L}(t)=\det\left(A\left(x,y,t\right)\right)_{x,y=1}^{N}=\det\left(e^{-i(x+y)ht}i^{x-y}J_{x-y}(\omega_t)\right)_{x,y=1}^{N}\,.
    \label{eq:Loc_st}
\end{equation}
In the limit $h\to 0$ we recover the results for free fermions reported in Ref.~\cite{krapivsky2018}:
\begin{equation}
    \lim_{h\to 0}\mathcal{L}(t)=\det\left( i^{x-y} J_{x-y}(2gt)\right)_{x,y=1}^{N}\,.
\end{equation}

To compute the large-$N$ limit of Eq.~\eqref{eq:Loc_st}, we first factor out
its phases. In every term of the sum over permutations, $(y_1,\dots,y_N)$ is a
permutation of $(1,\dots,N)$, so that $\sum_{x=1}^{N}y_x=\sum_{x=1}^{N}x=N(N+1)/2$.
The phase carried by each term is therefore the same,
\begin{equation}
  \prod_{x=1}^{N} i^{\,x-y_x}e^{-ih(x+y_x)t}
  = i^{\sum_{x}(x-y_x)}\,e^{-iht\sum_{x}(x+y_x)}
  = e^{-ihtN(N+1)}\,,
\end{equation}
and it can be taken out of the determinant.
Thus
\begin{align}
     \det\left(i^{x-y}e^{-i(x+y)ht}J_{x-y}(\omega_t)\right)_{x,y=1}^{N} &= e^{-ihtN(N+1)}\sum_{y_1,\dots,y_N}\sigma (y_1,\dots, y_N) J_{1-y_1}\dots J_{N-y_N}(\omega_t) \nonumber \\
     &= e^{-ihtN(N+1)} \det(J_{x-y}(\omega_t))_{x,y=1}^N\,.
\end{align}
The Loschmidt amplitude determines the whole first-detection statistics.  As
shown in Eq.~\eqref{eq:phi_differentsite} of Sec.~\ref{sec:generating} (for the return problem one sets $\ket{m}=\ket{0}$), the first-detection amplitudes $\phi_n$ and
the probabilities $F_n$ follow from
 \begin{equation}
  \hat{\mathcal{L}}(z)=\sum_{n\geq1}z^{n}\mathcal{L}(n\tau).
  \label{eq:phifromL}
\end{equation}
An overall time-dependent phase in $\mathcal{L}$ is therefore irrelevant: if
$\mathcal{L}'(t)=e^{iat}\mathcal{L}(t)$ then
$\hat{\mathcal{L}}'(z)=\hat{\mathcal{L}}(e^{ia\tau}z)$, hence
$\phi'_n=e^{ian\tau}\phi_n$ defined in Eq.~\eqref{eq:phi_n_sup_def} and $F'_n=F_n$ in Eq.~\eqref{eq:Fn_supp_def}. Physically, in fact, it corresponds to an energy shift.
Thus, we can ignore the term $e^{-ihtN(N+1)}$ considering the limit of $N\to\infty$. We redefine the Loschmidt amplitude as 
\begin{equation}
    \mathcal{L}(t)=\det(J_{x-y}(\omega_t))\,.
\label{eq:Loschmidt_final}
\end{equation}
Let us note that this can be obtained from the case with no longitudinal field~\cite{krapivsky2018}
by means of the minimal substitution $2gt\to\omega_t$. The same substitution gives the limit
$N\to\infty$ from the corresponding results at $h=0$. For the state \eqref{eq:initial_state}, with
two domain walls, $\mathcal{L}(t)=\lim_{N\to\infty}\det\big(J_{x-y}(2gt)\big)_{x,y=1}^N=e^{-(gt)^2}$ (see Refs.~\cite{krapivsky2018, Viti_2016}).
For a single domain wall, i.e., fermions filling a half-line, relevant for instance for modeling
2D interfaces~\cite{PhysRevLett.129.120601,PhysRevB.107.024306}, the Loschmidt amplitude at $h=0$
is $e^{-(gt)^2/2}$~\cite{krapivsky2018}, hence $\mathcal L(t)=e^{-\omega_t^2/8}$ after minimal substitution. Hereafter, we consider the state in Eq.~\eqref{eq:initial_state}, with two domain walls.
\section{Generating function of the first detection probability amplitudes}
\label{sec:generating}
In this section, we consider the application of the stroboscopic measurement protocol on top of the unitary dynamics of Sec.~\ref{sec:Loschmidt}. In Subsec.~\ref{subsec:single_particle_measurement}, we first analyze the first-detection-time statistics for a single particle evolving with the Wannier-Stark Hamiltonian. In Subsec.~\ref{subsec:many_particle_measurements}, we extend the analysis to the many-body case, where detection of a target many-body state is considered.
\subsection{Single particle results}
\label{subsec:single_particle_measurement}
Since in this section we consider a single particle, to simplify the notation we denote by $\ket{n}$ the state in which the particle is localized on site $n$. The particle is initially prepared in $\ket{\psi(0)}=\ket{m}$, and we compute the first detection probability in the target state $\ket{0}$, which can be analytically derived using the generating-function formalism previously introduced, see, e.g., Ref.~\cite{friedman2016,friedman2017,thiel2018a}. We define the time evolution operator and its $z$-transform:
\begin{equation}
    U(t)=e^{-i tH}\,,\quad \hat U(z)=\sum_{n=1}^\infty z^nU(n\tau)\,.
\end{equation}
Let $D=\ket{0}\bra{0}$ be the projector on the detection state.
To compute the first-detection probability distribution it is convenient to define the unnormalized vector (cf. Eq.~(3) of main text):
\begin{equation}
\ket{\theta_n}=  U(\tau)  \left[(1-D)  U(\tau)\right]^{n-1} \ket{\psi(0)}  \,.
\end{equation}
We have that 
\begin{equation}
    F_n=|\braket{0|\theta_n}|^2,
\label{eq:Fn_supp_def}
\end{equation}
while the first-detection probability amplitude and its $z$-transform are defined as
\begin{equation}
    \phi_n=\braket{0|\theta_n}\,,\qquad \hat{\phi}(z)=\sum_{n=1}^\infty z^n \phi_n\,.
\label{eq:phi_n_sup_def}
\end{equation}
The first detection probability amplitudes can be recovered from the $z$-transform $\hat\phi(z)$  via
\begin{equation}
    \phi_n=\frac{1}{n!}\frac{d^n}{dz^n}\hat\phi(z)\lvert_{z=0}
    \label{eq:phizinverse_der}
\end{equation}
or, equivalently, by
\begin{equation}
    \phi_n=\frac{1}{2\pi i}\oint dz\,\frac{\hat\phi(z)}{z^{n+1}}\,.
    \label{eq:phyzinverse_int}
\end{equation}
The relation between the generating function $\hat{\phi}(z)$ and the $z$-transform of the Loschmidt amplitude in Eq.~\eqref{eq:phifromL} can be derived from the quantum renewal equation, see, e.g., Refs.~\cite{friedman2016,friedman2017,thiel2018a}, and it reads as 
\begin{equation}
\hat{\phi}(z)=\frac{\bra{0}\hat{U}(z)\ket{m}}{1+\bra{0}\hat{U}(z)\ket{0}}\,.    
\label{eq:phi_differentsite}
\end{equation}
In general for one particle in the Stark potential, one has that \cite{Hartmann_2004}
\begin{equation}
\bra{n} U(t) \ket{n'}=J_{n-n'}\left( \omega_t\right)  e^{i(n-n')\pi/2} e^{-i(n+n')ht} \qquad \text{with} \qquad \omega_t=2\ell \sin{\left(ht\right)}\,.
\label{eq:time_evolution}
\end{equation}
For the Loschmidt amplitude, which is obtained upon setting $n=n'$, this expression coincides with Eq.~\eqref{eq:Loc_st} in the case $N=1$, as it must be. So one can obtain 
\begin{equation}
\begin{split}
\bra{0}\hat U(z)\ket{\psi(0)}
&=e^{im\pi/2} \sum_{n=1}^\infty z^n J_m(\omega_{n\tau}) e^{-ihmn\tau}\,,
\end{split}
\end{equation}
and
\begin{equation}
\begin{split}
    \hat{\phi}(z)
    &=e^{i m \pi/2}\frac{ \sum_{n=1}^\infty z^n J_m(\omega_{n\tau})  e^{-inmh\tau}} {
    \sum_{n=0}^\infty z^n J_0(\omega_{n\tau})}\,.
\end{split}
\label{eq:Phiz_mgeneric}
\end{equation}
Equation~\eqref{eq:Phiz_mgeneric} allows us to derive the expression for $F_n$ in different contexts. 

A first interesting scenario occurs when the time interval between measurements coincides with the period of the Bloch oscillations, i.e., $\tau = T_B = \pi/h$. In this case, noting that $\omega_{n\tau}=\omega_{n\pi/h}=0$ for every $n$ and $J_m(0) = \delta_{m,0}$, Eq.~\eqref{eq:Phiz_mgeneric} reduces to
\begin{equation}
    \hat{\phi}(z)=\delta_{0,m}\left(1-\frac{1}{J_0(0)\sum_{n=0}^{\infty}z^n}\right)=\delta_{0,m} z\,,
\end{equation}
which leads to $F_1 = \delta_{m,0}$ and $F_n = 0$ for $n > 1$. This simple result is a manifestation, in the first-detection probability, of the localized oscillatory behavior of the model. Indeed, it is straightforward to verify that $\ket{\psi(nT_B)} = \ket{\psi(0)} = \ket{m}$.

Another interesting regime emerges when $\tau$ is chosen to be a unit fraction of the period of the Bloch oscillations, namely when $h\tau=\pi/q$ with $q\in\mathbb{N}^+$. This choice is not restrictive. Since $U(T_B)=\mathbb{1}$, the dynamics repeats itself after $q$ measurements for any rational fraction $\tau=bT_B/q$, with $b$ and $q$ coprime. The derivation below therefore applies also to this case, upon replacing $\pi/q$ with $b\pi/q$: the decay of $F_n$ is still exponential, and only its rate depends on $b$ (see also Sec.~\ref{sec:irrational}). We now show that, for measurements performed at any site $m$ and for any $q \in \mathbb{N}^+$, the return probability $F_n$ decays exponentially at long-times. This can be proved by first noting that
\begin{equation}
    \omega_{k\tau}=2\ell\sin\left(\frac{k\pi}{q}\right)\quad \text{for } k=1,\dots , 2q\,
\end{equation}
assumes at most $2q$ different values. We can then rearrange the numerator of Eq.~\eqref{eq:Phiz_mgeneric} by taking into account the multiple occurrences of the same argument  in the Bessel functions as 
\begin{equation}
\begin{split}
    \sum_{n=1}^\infty z^n J_m(\omega_{n\tau})e^{-inmh\tau} 
    &=\frac{\sum_{p=1}^{2q}(ze^{-im\pi/q})^pJ_m(\omega_{p\pi/(qh)})}{1-z^{2q}}\,,
\end{split}
\end{equation}
similarly, the denominator can be rewritten as
\begin{equation}
    \sum_{n=0}^{\infty} z^n J_0(\omega_{n\tau})=
    \frac{\sum_{p=0}^{q-1} J_0(\omega_{p\pi/(qh)}) z ^p}{1-z^q}.
\end{equation}
By combining these two expressions, we obtain
\begin{equation}
    \hat\phi(z)=\frac{i^m\sum_{p=1}^{2q}(ze^{-im\pi/q})^pJ_m(\omega_{p\pi/(qh)})}{\left(1+z^{q}\right)\sum_{p=0}^{q-1} J_0(\omega_{p\pi/(qh)}) z ^p}\,.\label{eq:intperiod_oneparticle_general}
\end{equation}
Let us note that $\hat\phi(z)$ is a meromorphic function, i.e., it is analytic in the whole complex plane except for isolated poles, located at the zeros of the denominator. As a consequence, the long-time asymptotics of $\phi_n$ for $n\gg 1$ is determined by the pole $z^{*}$ closest in absolute value to the origin $\hat\phi(z)\sim1/(z-z^*)$.  From Eq. \eqref{eq:phyzinverse_int} one can easily see that
\begin{equation}
    \phi_n\sim (z^*)^{-n}.
\label{eq:exponential_scaling}
\end{equation}
We conclude that the exponential decay is a general feature of the single particle problem, independent of the initial site, provided that $\tau$ is a rational fraction of $T_B$. Moreover the numerator is at most of degree $2q$ and the denominator does not depend on $m$, thus the return probability can depend on $m$ only via a multiplicative factor. This implies that the initial position $\ket{m}$ of the particles can only affect the amplitude of the decay, but not the asymptotic exponential scaling in Eq.~\eqref{eq:exponential_scaling}.
As a specific example of these features, we consider the case where measurements are taken at half period $(\tau=\pi/2h)$, so that
\begin{equation}
    J_m(\omega_{n\tau})=
    \begin{cases}
        0\quad &\text{for }n\mod4=0    \\
        J_m(2\ell ) \quad &\text{for }n\mod 4=1 \\
        0 \quad&\text{for }n\mod 4=2 \\
        J_m(-2\ell)=(-1)^m J_m(2\ell) \quad&\text{for }n\mod4=3. \\
    \end{cases}
\label{eq:bessel_J_q_2}
\end{equation}
Using Eq.~\eqref{eq:bessel_J_q_2} into the general result \eqref{eq:intperiod_oneparticle_general} (with $q=2$ therein) we get 
\begin{equation}
    \hat\phi(z)=\frac{ z(1+z^2) J_m(2\ell)}{\left[1+z J_0(2\ell)\right](1+z^2)}=\frac{ z J_m(2\ell)}{1+z J_0(2\ell)} \,.
\end{equation}
This expression can be easily expanded, obtaining:
\begin{equation}
    \hat\phi(z)= J_m(2\ell) \sum_{n=1}^\infty (-1)^{n-1}  [J_0(2\ell)]^{n-1} z^n\,,
\end{equation}
thus
\begin{equation}
    \phi_n=(-1)^{n-1}  J_m(2\ell)[J_0(2\ell)]^{n-1}\qquad\text{and}\qquad F_n=J_m(2\ell)^2 [J_0(2\ell)]^{2(n-1)} \,.
\label{eq:Fn_differentsite}
\end{equation}
This result shows the exponential decay of the first-detection probability, where the initial-site position $m$ enters only in the amplitude $J_m(2\ell)$.
\subsection{Many-Body results}
\label{subsec:many_particle_measurements}
In this subsection we go beyond the single-particle scenario and consider an initial state of $N$ fermions occupying consecutive sites from $1$ to $N$ as in Eq.~\eqref{eq:initial_state}. We consider the limit of an infinite chain extending from $-\infty$ to $+\infty$ and the return problem, where the targeted many-body state coincides with the initial one.
Inserting the Loschmidt amplitude of Eq.~\eqref{eq:Loschmidt_final} into the renewal equation gives the first-detection amplitude $\phi_n$. As in the single-particle case of Subsec.~\ref{subsec:single_particle_measurement}, we take the measurement interval to be a unit fraction of the Bloch period, $\tau=T_B/q=\pi/(qh)$ with $q\in\mathbb{N}^+$. Also here this is not restrictive, since we only use that $\mathcal{L}((n+q)\tau)=\mathcal{L}(n\tau)$, which holds for any $\tau=bT_B/q$. In fact,
\begin{equation}
\begin{split}
    \hat{\mathcal{L}}(z)&=\sum_{n\geq 1 } z^n \mathcal{L}(n\tau)=\sum_{n\geq0} \sum_{k=1}^{q} z^{qn+k} \mathcal{L}(k\tau)= \\
    &=\sum_{n\geq0} z^{qn} \sum_{k=1}^{q} z^{k} \mathcal{L}(k\tau)=\frac{\sum_{k=1}^{q} z^{k} \mathcal{L}(k\tau)}{1-z^q}\,,
\end{split}
\end{equation}
thus
\begin{equation}
\hat\phi(z)=\frac{\hat{\mathcal{L}}(z)}{1+\hat{\mathcal{L}}(z)}=\frac{\sum_{k=1}^{q} z^{k} \mathcal{L}(k\tau)}{1-z^q+ \sum_{k=1}^{q} z^{k}\mathcal{L}(k\tau)}\,,
\label{eq:phiz_manybody_final}
\end{equation}
which is Eq.~(7) of the main text.
Similarly to the single-particle case in Eq.~\eqref{eq:intperiod_oneparticle_general}, $\hat{\phi}(z)$ is a rational function with only pole singularities since both the numerator and denominator are finite-degree polynomials. The zeroes of the denominator correspond to simple poles for $\phi(z)$. As a result, asymptotically, we always have an exponential decay of the return probability $\phi_n \sim |z^*|^{-n}$, where $z^*$ is the closest root of the polynomial at the denominator. For example, one can specialize \eqref{eq:phiz_manybody_final} to the case $q=2$, obtaining
\begin{equation}
    \hat\phi(z)=\frac{z^{2}+e^{-g^{2}/h^{2}}z}{1+e^{-g^{2}/h^{2}}z}\,.
    \label{eq:phizInfinteFermions}
\end{equation}
We remark that the ultimate reason behind the rational function structure of the generating function \eqref{eq:phiz_manybody_final} relies in the discrete and equispaced spectrum of the Wannier-Stark Hamiltonian \eqref{eq:ham}. As a consequence of the latter, indeed, the Loschmidt amplitude $\mathcal{L}(n \pi/(q h))$ assumes only a finite set of values resulting in a polynomial of finite order, exponential decay of the $F_n$ and recurrence $\sum_{n \geq 1}F_n=1$. Nonergodicity and revivals of the Wannier-Stark unitary dynamics are thus tightly connected to the asymptotic properties of the first-detection probability.   

\section{Many-particles to single-particle crossover}
\label{sec:crossover}
In Figs.~3(a),(b) of the main text we identified a crossover, from a quasi-single particle behavior at strong fields $h\gtrsim g$ where $F_n$ is approximately independent on the number $N$ of fermions, to the many-particle enhancement of Fig.~3(c) visible only for weak fields $h \lesssim g$. We here explain the origin of this phenomenon. 

At strong fields, the block of $N$ adjacent fermions in the initial state \eqref{eq:initial_state} behaves as a single object, and the
first-detection statistics becomes independent of $N$.  This follows from the Loschmidt amplitude of Eq.~\eqref{eq:Loc_st}.  For strong fields $h\gtrsim g$, one has small
$\omega_t\le 2\ell$ and $J_0=1-\omega_t^{2}/4$, $J_{\pm1}=\pm\omega_t/2$ and
$J_{\pm n}=O(\omega_t^{n})$. As a consequence, in the Leibniz expansion of the determinant \eqref{eq:Loc_st} only two classes of permutations
contribute to order $\omega_t^{2}$: the identity, which gives
$J_0^{N} \approx 1-N\omega_t^{2}/4$, and the $N-1$ transpositions of neighbouring
sites, each contributing $-J_{-1}J_{1}=+\omega_t^{2}/4$.  Hence
\begin{equation}
  \mathcal{L}(t)=1-N\frac{\omega_t^{2}}{4}+(N-1)\frac{\omega_t^{2}}{4}
             +O(\omega_t^{4})
             =1-\frac{\omega_t^{2}}{4}+O(\omega_t^{4}).
\label{eq:Loschmidt_approximation}
\end{equation}
This is consistent with the exact limit $\mbox{exp}(-\omega_t^{2}/4)$ of
Sec.~\ref{sec:Loschmidt}. The result in Eq.~\eqref{eq:Loschmidt_approximation} can be interpreted as follows: each particle hopping leads to a reduction of $\omega_t^{2}/4$ in the return probability. In the interior of the block, however, the neighboring site is occupied and the exchange term between neighboring fermions, which returns the same Slater determinant, restores
exactly the term $\omega_t^{2}/4$. The bulk is consequently Pauli-blocked and only the two ends
of the block contribute, $\omega_t^{2}/8$ each. The two ends contribute independently as long as they cannot see each other,
which requires the block to be longer than the amplitude $2\ell$ of the Bloch oscillations.  For $N\gtrsim2\ell$ the Loschmidt amplitude, and accordingly $F_n$, is therefore independent of
the number of particles, as shown in Fig.~3(a) of main text. 
For $N\lesssim2\ell$, i.e., at weak
field, the expansion fails, the two ends interfere, and the $N$ dependence of
Fig.~3(b) of the main text appears.

The same conclusion can be reached by looking at the density equal-time correlations
\begin{equation}
    C_{xy}(t)=\langle n_x(t)n_y(t)\rangle-\langle n_x(t)\rangle\langle n_y(t)\rangle\,,\qquad n_x=c_x^\dagger c_x\,,
\end{equation}
where $\langle\cdot\rangle=\bra{\psi_0}\cdot\ket{\psi_0}$. Since the initial state is a Slater determinant and the Hamiltonian is quadratic, Wick's theorem applies. Using Eq.~\eqref{eq:Aker}, for $x\neq y$ one finds~\cite{PhysRevB.107.024306}
\begin{equation}
    C_{xy}(t)=-\left|\langle c_x^\dagger(t)c_y(t)\rangle\right|^2=-\left[\sum_{k=1}^{N}J_{x-k}(\omega_t)J_{y-k}(\omega_t)\right]^2\,.
\end{equation}
Two sites are therefore correlated only if a fermion starting from the same site $k$ can reach both of them. Since a fermion moves at most a distance of order $\ell$  from its initial site, correlations are negligible for $|x-y|\gg 2\ell$. In particular, for $\ell<1$ different lattice sites are only weakly correlated as $C_{xy}(t)=O(\ell^{2|x-y|})$ at all times. The two ends of the block are thus uncorrelated when $N\gg2\ell$,  in agreement with the discussion above.

\section{Preparation of spatially coherent states via postselection}
\label{sec:cat}
In this section we detail the explanation of the state-preparation protocol of the state in Eq.~(10) of main text. Here, we follow the approach presented in Refs~\cite{thiel2020, PhysRevResearch.4.023129,yin2025preparationcatstatesmanybody}. As in the main text, we consider in this section the measured site $\ket{\psi_M}=c_0^{\dagger}\ket{\emptyset}$, where the particle is detected at the origin. The initial state is, instead, $\ket{\psi_0}=c_1^{\dagger}\ket{\emptyset}$, with the particle localized on site $1$.

Quantum dynamics in the presence of repeated projective measurements naturally splits the Hilbert space into a \emph{dark} subspace $\mathcal{D}$ and its orthogonal bright complement $\mathcal{B}=\mathcal{D}^\perp$. By definition, the dark subspace consists of all states that are never detected by the measurement apparatus during the protocol. In the language of first passage processes, a dark state $\ket{\phi}$ satisfies $F_n=0$ and $S_n=1-\sum_{m<n} F_m=1$ for all $n$. Dark states are therefore the only states that survive under post-selection on the ``no-click’’ outcome. To characterize the structure of this dark subspace we consider the stroboscopic evolution operator
\begin{equation}
    U(\tau) = e^{-i H \tau},
\end{equation}
which governs the unitary dynamics between consecutive measurements.  
Its eigenvectors are the \emph{quasi-energy eigenstates}, defined by
\begin{equation}
    U(\tau)\ket{E_{l,m}} = e^{-i\lambda_l}\ket{E_{l,m}},
\end{equation}
where $\lambda_l=\tau E_l\, \mbox{mod}\, 2\pi$ is the quasi-energy, $m=1,\ldots,g_l$ labels the degeneracy $g_l$ of the level labelled by $l$, and the set $\{\ket{E_{l,m}}\}$ forms a complete orthonormal basis. For the moment, we consider the case of nonresonant probing times $\tau$, in the sense of Eq.~(9) of the main text. Degeneracies in the energy spectrum therefore coincide with degeneracies in the quasi-energy spectrum of $U(\tau)$ and we label the eigenstates according to their energy. With these definitions, the evolution operator decomposes as
\begin{equation}
    U(\tau)=\sum_{l} e^{-i\lambda_l} P_l, 
    \qquad 
    P_l = \sum_{m=1}^{g_l} \ket{E_{l,m}}\bra{E_{l,m}}.
    \label{eq:evolution_operator_decomposition}
\end{equation}
Degeneracy in the quasi-energy spectrum leads to the emergence of dark states \cite{thiel2020, PhysRevResearch.4.023129}. Within a quasi-energy sector of degeneracy $g_l$, only one state,
\begin{equation}
    \ket{\beta_l}
    = \frac{P_l \ket{\psi_M}}{\sqrt{\bra{\psi_M} P_l \ket{\psi_M}}},
\label{eq:bright_basis}
\end{equation}
has nonzero detection amplitude and is thus bright. All remaining states in the energy sector $E_l$ that are orthogonal to $\ket{\beta_l}$ are necessarily dark, since for any such $\ket{\phi}$,
\begin{equation}
    \braket{\psi_M|\phi} 
    = \bra{\psi_M} P_l \ket{\phi}
    \propto \braket{\beta_l|\phi}
    = 0.
\end{equation}
Thus each quasi-energy sector of degeneracy $g_l$ contributes $g_l - 1$ nontrivial dark states.  
A complete and orthonormal dark basis may be constructed via a generalized Gram–Schmidt~\cite{golub2013matrix} procedure, giving the determinantal formula
\begin{equation}
    \ket{\delta_{l,m}} = N_m
    \begin{array}{|cccc|}
        \ket{E_1} & \ket{E_2} & \cdots & \ket{E_{m+1}} \\  
        \bra{\psi_M} E_1 \rangle & \bra{\psi_M} E_2 \rangle & \cdots & \bra{\psi_M} E_{m+1} \rangle \\ 
        \bra{\delta_{l,1}} E_1 \rangle & \bra{\delta_{l,1}} E_2 \rangle & \cdots & \bra{\delta_{l,1}} E_{m+1} \rangle \\  
        \vdots & \vdots & \ddots & \vdots \\
        \bra{\delta_{l,m-1}} E_1 \rangle & \bra{\delta_{l,m-1}} E_2 \rangle & \cdots & \bra{\delta_{l,m-1}} E_{m+1} \rangle 
    \end{array},
    \label{eq:darkbasis}
\end{equation}
with $N_m$ a normalization constant. 

We now consider the case of resonant probing times $\tau$ according to the definition in Eq.~(9) of main text. For these special $\tau$, resonances in the quasi-energy spectrum decouple from those in the energy spectrum since nondegenerate energy eigenstates $E_i$ and $E_j$ lead to degenerate quasienergies provided the condition \begin{equation}
    (E_i - E_j)\,\tau = 2\pi n, 
    \qquad n\in\mathbb{Z},
    \label{eq:resonance_condition_supp}
\end{equation}
is satisfied. This property can be exploited to prepare coherent superpositions of non-degenerate energy eigenstates via postselection in the ``no-click'' limit, as explained in Ref.~\cite{yin2025preparationcatstatesmanybody} and in the main text. Given the spectrum of the Wannier-Stark Hamiltonian in Eq.~\eqref{eq:defbop},
we choose the measurement interval to be a unit fraction of the Bloch period,
\begin{equation}
    \tau = \frac{T_B}{q} = \frac{\pi}{hq}, 
    \qquad q \in \mathbb{N}^+.
\end{equation}
Substituting into Eq.~\eqref{eq:resonance_condition_supp} yields
\begin{equation}
    i - j = nq, 
    \qquad n \in \mathbb{Z},
\end{equation}
so states whose site indices differ by multiples of $q$ become quasi-energy degenerate. The simplest nontrivial case is $q=2$, for which the Stark ladder splits into
two degenerate quasi-energy families,
\begin{equation}
\{\dots,E_{-3},E_{-1},E_{+1},E_{+3},\dots\}, \quad \mbox{and} \quad
\{\dots,E_{-4},E_{-2},E_{0},E_{+2},\dots\}. 
\label{eq:distinct_quasi_energies}
\end{equation}
Here, with a slight abuse of notation, we are labelling degenerate quasienergy eigenstates with the corresponding energy eigenvalue $E_m$, rather than using the quasienergy eigenvalue $\lambda_m$. We denote the corresponding eigenstates as $\ket{\Psi_m}=b_m^{\dagger}\ket{\emptyset}$ according to Eq.~\eqref{eq:defbop} and the definitions of the main text. The knowledge of these degenerate quasienergy states can now be exploited to construct a orthonormal basis of dark states acccording to Eq.~\eqref{eq:darkbasis}. We note that such basis is infinite dimensional in the thermodynamic limit. However, the coefficients of each dark state on the eigenstates $\ket{\Psi_m}$ are controlled by the overlaps $\braket{\psi_M|\Psi_m}$, as one can see from Eq.~\eqref{eq:darkbasis}. The magnitude of these overlaps is, in turn, controlled by the single parameter $\ell=g/h$: 
\begin{equation}
    \braket{\psi_M|\Psi_m} = J_{-m}(\ell)
    = (-1)^{m} J_{m}(\ell),
    \qquad
    \lvert J_{m}(\ell)\rvert \simeq
    \frac{1}{\lvert m\rvert !}\left(\frac{\ell}{2}\right)^{\lvert m \rvert},
    \label{eq:overlaps}
\end{equation}
so that for $h\gg g$ the pair $\ket{\Psi_{\pm 1}}$ of states localized in closest proximity to $\ket{\psi_M}$ acquires dominant weight compared to the eigenstates with
$\lvert m\rvert\ge2$, up to corrections of order $\ell$.  Retaining only
$\{\ket{\Psi_{-1}},\ket{\Psi_{+1}}\}$ and applying Eq.~\eqref{eq:darkbasis} (this approximately reduces to the determinant of a $2\times 2$ matrix),
the two overlaps in Eq.~\eqref{eq:overlaps} are equal and opposite, and the
determinant yields
\begin{equation}
    \ket{\phi_{\mathrm{cat}}}
    = \frac{1}{\sqrt{2}}\left(\ket{\Psi_{-1}} + \ket{\Psi_{+1}}\right),
\label{eq:cat_state_suppl}
\end{equation}
consistently with Eq.~(10) of main text. The relative plus sign is a consequence
of $\braket{\psi_M|\Psi_1}=J_{-1}(\ell)=-J_{1}(\ell)=-\braket{\psi_M|\Psi_{-1}}$: the two ladder states adjacent to the
measured site have opposite amplitude there, so it is their sum that is
invisible to the detector. This is also the reason why it is necessary to consider an initial state $\ket{\psi_0} \neq \ket{\psi_M}$, with $\braket{\psi_0|\phi_{\mathrm{cat}}}\neq 0$, since the measured state has zero overlap with the cat state \eqref{eq:cat_state_suppl}. The latter would thus be inaccessible to the state-preparation protocol here presented if the system is initialized in $\ket{\psi_M}$, see also the discussion in Ref.~\cite{yin2025preparationcatstatesmanybody}.
\begin{figure}
\includegraphics[width=0.494\columnwidth]{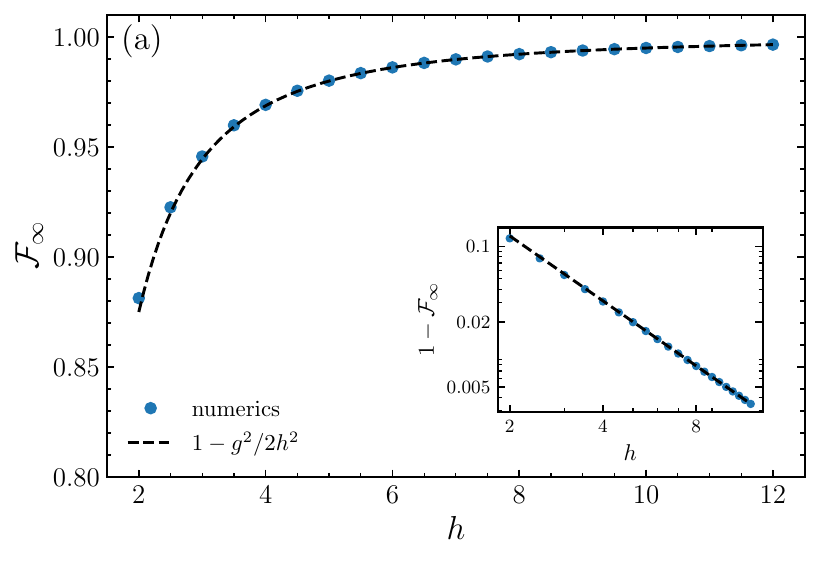} 
\includegraphics[width=0.494\columnwidth]{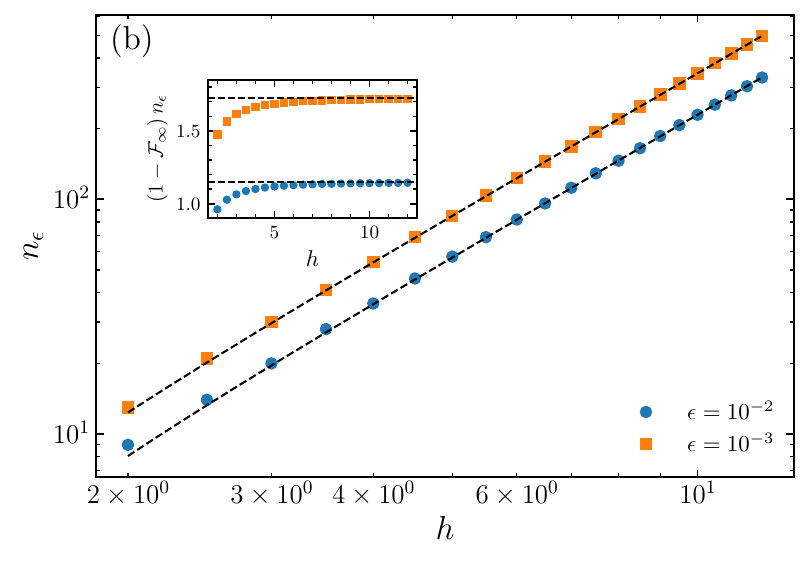} 
\caption{\textbf{Preparation of the cat state
$\ket{\phi_{\mathrm{cat}}}$ by
repeated null measurements on site $0$, with the particle initialized on site $1$}.
(a) Asymptotic fidelity
$\mathcal{F}_\infty = \lim_{n\to\infty}|\braket{\phi_{\mathrm{cat}}|\psi_n}\rvert^{2}$
as a function of the field $h$ (circles) at the end of each run; the dashed line is the prediction
$1-g^{2}/2h^{2}$ of Eq.~\eqref{supeq:residual_inf}. Inset: the same data as $1-\mathcal{F}_\infty$ on a
double logarithmic scale, where the $h^{-2}$ law is a straight line.
(b) Number of measurements $n_\epsilon$ required to come within $\epsilon$ of
the plateau, for $\epsilon = 10^{-2}$ (circles-bottom) and $\epsilon = 10^{-3}$
(squares-top), within the same runs of $\lceil 25/\gamma\rceil+60$ measurements. $n_\epsilon$ is
the first $n$ such that $|\mathcal F_n-\mathcal F_\infty|\le\epsilon$; since $\mathcal F_n$
approaches $\mathcal F_\infty$ monotonically, it stays within $\epsilon$ afterwards. The dashed
lines are
$n_\epsilon = \gamma^{-1}\ln(K/\epsilon)$ with $\gamma = -2\ln J_0(2\ell)$.  A stronger field improves the fidelity and slows
the convergence by the same power of $h$, so that, for $h$ large, the product
$(1-\mathcal{F}_\infty)\,n_\epsilon$ is asymptotically independent of both $g$ and $h$ as shown in the inset of panel (b).  Data for $g=1$, $\tau = T_B/2 = \pi/2h$
and a chain of $L=300$ sites.}
\label{fig:S1}
\end{figure}


The sites discarded above are not irrelevant; as shown below, they fix the residual infidelity of the prepared state.
We define the survival operator $S=(1-\ket{\psi_M}\bra{\psi_M})U(\tau)$. The rate at which the fidelity reaches its asymptotic value is set by the bright eigenvalue of $S$ with the largest modulus $|\lambda|<1$ (bright eigenvalues have modulus smaller than 1), while the overlap of the initial state with the corresponding bright eigenstate only enters the prefactor. The case $\tau=T_B/2$ is particularly simple since, as we show below, apart from the trivial eigenvalue $\lambda=0$ there is a single bright eigenvalue. This is expected since the number of bright eigenvalues is $w_F-1$, where $w_F$ is the number of distinct Floquet quasi-energies \cite{thiel2020, PhysRevResearch.4.023129}. In our case $w_F=2$ according to Eq.~\eqref{eq:distinct_quasi_energies}. Following Ref.~\cite{PhysRevResearch.4.023129}, we use the matrix determinant lemma~\footnote{For an invertible $N\times N$ matrix $A$ and vectors $u,v\in\mathbb{C}^N$, $\det(A+uv^T)=(1+v^TA^{-1}u)\det A$.}, to write
\begin{equation}
    \det(\lambda\mathbb{1}-S)=\lambda\,\det(\lambda \mathbb{1}-U)\,\bra{\psi_M}\left(\lambda \mathbb{1}-U\right)^{-1}\ket{\psi_M}\,.
\label{eq:identity_supplemental}
\end{equation}
The eigenvalue $\lambda=0$ corresponds to the state $U^{-1}\ket{\psi_M}$, since $SU^{-1}\ket{\psi_M}=0$; this component is removed by the first measurement. This is intuitive because initializing the system in $U^{-1}\ket{\psi_M}$, detection is certain on the first attempt. \textit{The dark states are the eigenstates of $U$ orthogonal to $\ket{\psi_M}$}: they are also eigenstates of $S$, with $|\lambda|=1$. The eigenvalues with $0<|\lambda|<1$ are the solutions from Eq.~\eqref{eq:identity_supplemental} of
\begin{equation}
\label{eq:psim_det_bright}
    \bra{\psi_M}\left(\lambda \mathbb{1}-U\right)^{-1}\ket{\psi_M}=0\,.
\end{equation}
For $\tau=T_B/2$ one has $U\ket{\Psi_m}=e^{-iE_m\tau}\ket{\Psi_m}=(-1)^m\ket{\Psi_m}$, so that $U$ has only two eigenvalues and
\begin{equation}
    U=P_+-P_{-}\,,\qquad P_{\pm}=\sum_{m\ \mathrm{even/odd}}\ket{\Psi_m}\bra{\Psi_m}\,.
    \label{eq:decompositionU}
\end{equation}
The weights of the measured site on the two eigenspaces are
\begin{equation}
    w_{\pm}=\bra{\psi_M} P_{\pm}\ket{\psi_M}=\sum_{m\ \mathrm{even/odd}}J_m^2(\ell)\,,\qquad w_++w_-=1\,.
\end{equation}
Equation~\eqref{eq:psim_det_bright} then reads
\begin{equation}
    \frac{w_+}{\lambda-1}+\frac{w_-}{\lambda+1}=0\,,
\end{equation}
whose unique solution is
\begin{equation}
    \lambda_b=w_{-}-w_+=-\sum_{m}(-1)^mJ_m^2(\ell)=-\sum_{m}J_m(\ell)J_{-m}(\ell)=-J_0(2\ell)\,,
    \label{eq:lambdab_value}
\end{equation}
where we used $(-1)^mJ_m(\ell)=J_{-m}(\ell)$ and $\sum_m J_{m}(x)J_{n-m}(y)=J_n(x+y)$~\cite{NIST:DLMF}. The dark subspace $\mathcal{D}$ is thus $L-2$ dimensional and can be constructed on the basis of the two degenerate Floquet quasi-energies \eqref{eq:distinct_quasi_energies} according to Eq.~\eqref{eq:darkbasis}. Its orthogonal bright complement $\mathcal{B}$ is two dimensional and spanned by the right eigenstates $\ket{\lambda^r}$ of the survival operator $S$ with eigenvalues $\lambda=0$ ($\ket{0^r}=U^{-1}\ket{\psi_M}$) and $\lambda_b$. This set can be equivalently constructed from the linear span of $\ket{\beta_\pm}=P_\pm\ket{\psi_M}/\sqrt{\braket{\psi_M|P_{\pm}|\psi_M}}$ in Eq.~\eqref{eq:bright_basis}, since the aforementioned bright eigenstates $\ket{\lambda^r}$ of $S$ can be written as a linear superposition of $\ket{\beta_{\pm}}$ \cite{thiel2020, PhysRevResearch.4.023129}. In fact, $\ket{\lambda_b^r}$ is, up to a phase, the unique state in $\mathcal{B}$ orthogonal to
$\ket{\psi_M}$. Since $\braket{\psi_M|\beta_\pm}=\sqrt{w_\pm}$ and $w_++w_-=1$, the normalized state is
\begin{equation}
\ket{\lambda_b^r}=\sqrt{w_-}\,\ket{\beta_+}-\sqrt{w_+}\,\ket{\beta_-}\,.
\label{eq:lambdab_state}
\end{equation}
We quantify the preparation by the fidelity of the state after $n$ null outcomes,
$\ket{\psi_n}=S^n\ket{\psi_0}/\|S^n\ket{\psi_0}\|$, with the target cat state $\ket{\phi_{\rm cat}}$ in Eq.~\eqref{eq:cat_state_suppl},
\begin{equation}
    \mathcal{F}_n=|\braket{\phi_{\rm cat}|\psi_n}|^2
    =\frac{|\bra{\phi_{\rm cat}}S^n\ket{\psi_0}|^2}{\|S^n\ket{\psi_0}\|^2}\,,
\label{sup:fidelity_def}
\end{equation}
where $\|\ket{\psi}\|=\sqrt{\braket{\psi|\psi}}$.
We decompose
\begin{equation}
\ket{\psi_0}=a_{\mathcal{D}}\ket{d}+a_{\mathcal{B}}\ket{b_0}\,,\qquad
\ket{b_0}=\frac{P_{\mathcal B}\ket{\psi_0}}{\|P_{\mathcal{B}}\ket{\psi_0}\|}\,,\qquad
\ket{d}=\frac{P_{\mathcal D}\ket{\psi_0}}{{\|P_{\mathcal{D}}\ket{\psi_0}\|}}\,,
\label{eq:decomposition_psi0}
\end{equation}
where
\begin{equation}
P_{\mathcal B}=\ket{\beta_+}\bra{\beta_+}+\ket{\beta_-}\bra{\beta_-}\,,\qquad
P_{\mathcal D}=\mathbb{1}-P_{\mathcal B}\,,
\label{eq:projectors_BD}
\end{equation}
are the projectors on $\mathcal B$ and $\mathcal D$, respectively. The coefficients $a_{\mathcal D}=\|P_{\mathcal D}\ket{\psi_0}\|$ and $a_{\mathcal B}=\|P_{\mathcal B}\ket{\psi_0}\|$ are real and non-negative by definition, since any phase is included in $\ket{d}$ and $\ket{b_0}$, and they satisfy $a_{\mathcal D}^2+a_{\mathcal B}^2=1$.
Since $\ket{\psi_M}=\sqrt{w_+}\ket{\beta_+}+\sqrt{w_-}\ket{\beta_-}\in\mathcal B$ and
$\ket{d}\in\mathcal D=\mathcal B^\perp$, we have $\braket{\psi_M|d}=0$. Therefore
\begin{equation}
\braket{\psi_M|b_0}=\frac{\braket{\psi_M|\psi_0}-a_{\mathcal D}\braket{\psi_M|d}}{a_{\mathcal B}}=\frac{\braket{0|1}-0}{a_{\mathcal B}}=0\,,
\end{equation}
i.e., \ $\ket{b_0}$ is a state of $\mathcal B$ orthogonal to $\ket{\psi_M}$. Since $\mathcal B$ is two-dimensional, $\ket{b_0}$ is necessarily equal, up to a phase, to the only normalized state in $\mathcal B$ orthogonal to $\ket{\psi_M}$, i.e., $\ket{b_0}=e^{i\theta}\ket{\lambda_b^r}$. Therefore, $S\ket{b_0}=\lambda_b\ket{b_0}$, independently of $\theta$. On $\mathcal D$, $S$ acts as
$U$. In fact $U$ maps $\mathcal D$ into itself and $\mathcal D\perp\ket{\psi_M}$, therefore
\begin{equation}
 S\ket{d}=(\mathbb{1}-\ket{\psi_M}\bra{\psi_M})U\ket{d}=U\ket{d}   \,.
\end{equation}
Thus
\begin{equation}
    S^n\ket{\psi_0}=a_{\mathcal{D}}U^n\ket{d}+a_{\mathcal{B}}\lambda_b^{\,n}\ket{b_0}\,,
\label{eq:sn_action}
\end{equation}
where the first term lies in $\mathcal D$ and the second in $\mathcal B$, so that they are orthogonal.
Since $U$ is unitary and $\lambda_b=-J_0(2\ell)$ [see Eq.~\eqref{eq:lambdab_value}],
\begin{equation}
\|S^n\ket{\psi_0}\|^2= a_{\mathcal{D}}^2+J_0^{2n}(2\ell)a_{\mathcal{B}}^2\,.
\label{eq:norm_sn}
\end{equation}
The cat state belongs to $\mathcal D$, so that $\braket{\phi_{\rm cat}|b_0}=0$, and it is an eigenstate
of $U$ with eigenvalue $-1$. Hence
\begin{equation}
    \bra{\phi_{\rm cat}}S^n\ket{\psi_0}=a_\mathcal{D}\bra{\phi_{\rm cat}}U^n\ket{d}=a_{\mathcal{D}}(-1)^n\braket{\phi_{\rm cat}|d}
    =(-1)^n\braket{\phi_{\rm cat}|\psi_0}\,.
    \label{eq:numeratorfinfty}
\end{equation}
Inserting Eqs.~\eqref{eq:norm_sn} and~\eqref{eq:numeratorfinfty} into Eq.~\eqref{sup:fidelity_def} gives
\begin{equation}
    \mathcal{F}_n=\frac{|\braket{\phi_{\rm cat}|\psi_0}|^2}{a_{\mathcal{D}}^2+J_0^{2n}(2\ell)a_{\mathcal{B}}^2}\,,
    \label{eq:fidelityn}
\end{equation}
and, since $|J_0(2\ell)|<1$ for $\ell>0$,
\begin{equation}
    \mathcal{F}_\infty=\lim_{n\to\infty}\mathcal{F}_n=\frac{|\braket{\phi_{\rm cat}|\psi_0}|^2}{a_{\mathcal{D}}^2}\,.
    \label{eq:fidelityinfinity}
\end{equation}
The overlap between the cat state and the initial state is
\begin{equation}
    \braket{\phi_{\rm cat}|\psi_0}=\frac{J_0(\ell)+J_2(\ell)}{\sqrt2}=\frac{\sqrt2\,J_1(\ell)}{\ell}\,,
\end{equation}
where we used $\braket{n|\Psi_m}=J_{n-m}(\ell)$ from Eq.~\eqref{eq:defbop} and the recurrence
$J_{\nu-1}(x)+J_{\nu+1}(x)=(2\nu/x)J_\nu(x)$~\cite{NIST:DLMF}. Since $\ket{\beta_\pm}$ form an
orthonormal basis of $\mathcal B$, the dark weight is
\begin{equation}
    a_{\mathcal{D}}^2=1-|\braket{\beta_+|\psi_0}|^2-|\braket{\beta_-|\psi_0}|^2\,,\qquad
    \braket{\beta_{\pm}|\psi_0}=\frac{\braket{\psi_M|P_{\pm}|\psi_0}}{\sqrt{w_{\pm}}}\,.
    \label{eq:darkweight}
\end{equation}
Using $P_++P_-=\mathbb{1}$ and $U=P_+-P_-$ [Eq.~\eqref{eq:decompositionU}],
\begin{equation}
\begin{aligned}
\braket{\psi_M|P_{+}|\psi_0}+\braket{\psi_M|P_{-}|\psi_0}&= \braket{\psi_M|\psi_0}=0\,,\\
\braket{\psi_M|P_{+}|\psi_0}-\braket{\psi_M|P_{-}|\psi_0}&= \braket{\psi_M|U|\psi_0}=J_1(2\ell)\,,
\end{aligned}
\end{equation}
where $\braket{\psi_M|U|\psi_0}=\sum_m(-1)^mJ_{-m}(\ell)J_{1-m}(\ell)=J_1(2\ell)$ follows from the same
identities used in Eq.~\eqref{eq:lambdab_value}. Hence $\braket{\psi_M|P_{\pm}|\psi_0}=\pm J_1(2\ell)/2$.
From $w_++w_-=1$ and $w_--w_+=\lambda_b=-J_0(2\ell)$ we have $w_\pm=[1\pm J_0(2\ell)]/2$, so that
$4w_+w_-=1-J_0^2(2\ell)$ and Eq.~\eqref{eq:darkweight} gives
\begin{equation}
    a_{\mathcal{D}}^2=1-\frac{J_1^2(2\ell)}{4}\left(\frac{1}{w_+}+\frac{1}{w_-}\right)
    =1-\frac{J_1^2(2\ell)}{1-J_0^2(2\ell)}\,.
\end{equation}
For $\ell\ll1$, the series expansion of the Bessel functions~\cite{NIST:DLMF}
\begin{equation}
    J_\nu(x)=\sum_{k\ge 0}\frac{(-1)^k}{k!\,(k+\nu)!}\left(\frac{x}{2}\right)^{2k+\nu}
\end{equation}
gives
\begin{equation}
    a_{\mathcal{D}}^2=\frac{1}{2}+\frac{\ell^2}{8}+O(\ell^4)\,,\qquad
    |\braket{\phi_{\rm cat}|\psi_0}|^2=\frac{1}{2}-\frac{\ell^2}{8}+O(\ell^4)\,.
\end{equation}
Substituting in Eq.~\eqref{eq:fidelityinfinity}, we get
\begin{equation}
    1-\mathcal{F}_\infty=\frac{\ell^2}{2}+O(\ell^4)= \frac{g^2}{2h^2}+\dots\,.
\label{supeq:residual_inf}
\end{equation}
In Fig.~\ref{fig:S1}(a) we compare this prediction with the fidelity at the end of each run (see
caption), finding good agreement.

To study the approach to $\mathcal{F}_\infty$, we rewrite Eq.~\eqref{eq:fidelityn} using
Eq.~\eqref{eq:fidelityinfinity} and $a_{\mathcal{B}}^2=1-a_{\mathcal{D}}^2$:
\begin{equation}
    \mathcal{F}_n=\frac{\mathcal{F}_\infty}{1+r\,J_0^{2n}(2\ell)}\,,\qquad
    r=\frac{1-a_{\mathcal{D}}^2}{a_{\mathcal{D}}^2}\,.
\end{equation}
For $n$ large enough that $r\,J_0^{2n}(2\ell)\ll 1$, expanding the denominator gives
\begin{equation}
    \mathcal{F}_\infty-\mathcal{F}_n\simeq K e^{-\gamma n}\,,\qquad \gamma=-2\log|J_0(2\ell)|\,,
    \label{eq:finftyfndiff}
\end{equation}
with 
\begin{equation}
K=\mathcal{F}_\infty r\simeq 1-\ell^2+O(\ell^4).
\end{equation}
The number of measurements needed to reach a difference $\epsilon$ from $\mathcal{F}_\infty$ can be obtained by inverting Eq.~\eqref{eq:finftyfndiff}, obtaining
\begin{equation}
n_\epsilon=\gamma^{-1}\log \left(\frac{K}{\epsilon}\right)\simeq  \frac{1}{2\ell^2}\log(\epsilon^{-1})=\frac{h^2}{2g^2}\log\left(\epsilon^{-1}\right)\,.
\label{sup:neps}
\end{equation}

Equations \eqref{supeq:residual_inf} and \eqref{sup:neps} match the estimates provided after Eq.~(10) of the main text for the asymptotic fidelity $\mathcal{F}_{\infty}$ and the speed of convergence to the latter, respectively. In Fig.~\ref{fig:S1}(b) we test this prediction in log-log scale, showing $n_\epsilon$ vs $h$ for $g=1$ and two values of $\epsilon$, and we find good agreement. We therefore conclude that within the present state-preparation protocol the field $h$ controls the tradeoff between large fidelity with the final cat state (achieved at high $h$) and convergence speed (obtained for small $h$).
Both effects have the same origin, i.e., the localization of the particle at large $h$. On the one hand, the overlap of $\ket{\psi_0}$ with the dark states other than $\ket{\phi_{\rm cat}}$ is suppressed, and $\mathcal F_\infty\to1$. On the other hand, for $h\gg g$ the bright component $\ket{b_0}$, which has to be filtered out, is localized around the sites $\pm1$ and is rarely detected on site $0$. In fact, each null outcome multiplies its weight by $\lambda_b^2=J_0^2(2\ell)\simeq1-2\ell^2$ [see Eq.~\eqref{eq:norm_sn}], i.e., it removes only a small fraction $2\ell^2$ of it. The number of null outcomes needed to filter it out is therefore of order $1/(2\ell^2)$, consistently with Eq.~\eqref{sup:neps}. Note that $\lambda_b=-\braket{\psi_M|U|\psi_M}$ depends only on the measured site and on $\tau$: after the first null outcome, the bright component of the state is always proportional to $\ket{\lambda_b^r}$, and the initial state only determines its weight.

\section{Numerical methods}
\label{sec:numerical}
The figures of the main text are obtained with two different methods, depending on whether they require only the first-detection probabilities $F_n$ or the full wavefunction after a sequence of null measurements. In the first case we only need the Loschmidt amplitudes $\mathcal L_n$, which we know in closed form [Eq.~\eqref{eq:Loschmidt_final}]; as an independent check, we also compute them numerically by evolving Gaussian states~\cite{Surace2022} (Sec.~\ref{sec:gaussianstates}). In the second case we use exact diagonalization, since for $N>1$ a null measurement turns a Gaussian state into a non-Gaussian one (Sec.~\ref{sec:wavefunction}).

Figures~2 and 3 of the main text require only the sequence $F_n$. By the renewal equation~\cite{Dhar2015-1,friedman2016,friedman2017,thiel2018a,thiel2018_spectral,thiel2020}
\begin{equation}
    \phi_n=\mathcal{L}(n\tau)-\sum_{m=1}^{n-1}\mathcal{L}(m\tau)\,\phi_{n-m}\,,\qquad F_n=|\phi_n|^2\,,
\end{equation}
$F_n$ is fully determined by the Loschmidt amplitudes $\mathcal{L}(n\tau)=\bra{\psi_0}e^{-iHn\tau}\ket{\psi_0}$. We evaluate the latter through the result in  Eq.~\eqref{eq:Loschmidt_final}.

\subsection{Check against Gaussian-state numerics}
\label{sec:gaussianstates}
The exact formula for $\mathcal{L}_n$ can be checked independently. On an open chain of $L$ sites we
write $H$ in terms of the $L\times L$
single-particle matrix $\mathcal{H}$:
\begin{equation}
   H=\sum_{i,j=1}^{L}c_i^\dagger\,\mathcal H_{ij}\,c_j\,,\qquad \mathcal H_{jj}=2hj\,, \quad \mathcal H_{j,j\pm1}=-g\,.
   \label{eq:single_particle_hamiltonian}
\end{equation}
A Slater determinant of
$N$ fermions reads
\begin{equation}
    \ket{\psi}=\prod_{a=1}^{N}\Big(\sum_{j=1}^{L}u_{ja}\,c_j^\dagger\Big)\ket{\emptyset}\,,
\end{equation}
where the $a$-th column of the $L\times N$ matrix $u$ is the wavefunction of the $a$-th occupied
orbital, and $u^\dagger u=\mathbb 1_N$. In the initial state $\ket{\psi(0)}$ each orbital is localized on one of the
occupied sites $k_1,\dots,k_N$, i.e., \ $u_{ja}(0)=\delta_{j,k_a}$. 
The Heisenberg-picture operator
\begin{equation}
    c_j^\dagger(t)\equiv e^{iHt}c_j^\dagger e^{-iHt},
\end{equation}
obeys, using $[H,c_j^\dagger]=\sum_i\mathcal H_{ij}\,c_i^\dagger$,
\begin{equation}
    \partial_t c_j^\dagger(t)=i\,e^{iHt}[H,c_j^\dagger]\,e^{-iHt}=i\sum_{i}\mathcal H_{ij}\,c_i^\dagger(t)\,.
\end{equation}
This is a closed set of $L$ linear equations, so its solution is a linear combination of the creation operators at $t=0$, $c_j^\dagger(t)=\sum_i M_{ij}(t)\,c_i^\dagger$ with $M(0)=\mathbb 1$. Inserting this form gives $\partial_t M=i\,M\,\mathcal H$, hence $M(t)=e^{i\mathcal Ht}$. Evaluating at $-t$,
\begin{equation}
    e^{-iHt}c_j^\dagger e^{iHt}=c_j^\dagger(-t)=\sum_{i}c_i^\dagger\,[e^{-i\mathcal Ht}]_{ij}\,.
    \label{eq:cdag_t}
\end{equation}
The state at time $t$ is
\begin{equation}
    \ket{\psi(t)}=e^{-iHt}\ket{\psi (0)}=e^{-iHt}\prod_{a=1}^{N}\Big(\sum_{j=1}^{L}u_{ja}\,c_j^\dagger\Big)\ket{\emptyset}= \prod_{a=1}^{N}\Big(\sum_{j=1}^{L}u_{ja}\,e^{-iHt}c_j^\dagger e^{iHt}\Big)\ket{\emptyset}=\prod_{a=1}^{N}\Big(\sum_{i,j=1}^{L}u_{ja}\,[e^{-i\mathcal{H} t} ]_{ij}c^\dagger_i\Big)\ket{\emptyset}\,.
\end{equation}
Thus the evolution can be represented as 
\begin{equation}
\ket{\psi(t)}=\prod_{a=1}^{N}\Big(\sum_{j=1}^{L}u_{ja}(t)\,c_j^\dagger\Big)\ket{\emptyset}\,,\qquad\text{with}\qquad u_{ja}(t)=\sum_{i=1}^{L}\left[e^{-i\mathcal{H} t}\right]_{ji} u_{ia}(0),
\end{equation}

\begin{figure}[t]
    \centering
    \includegraphics[width=0.53\columnwidth]{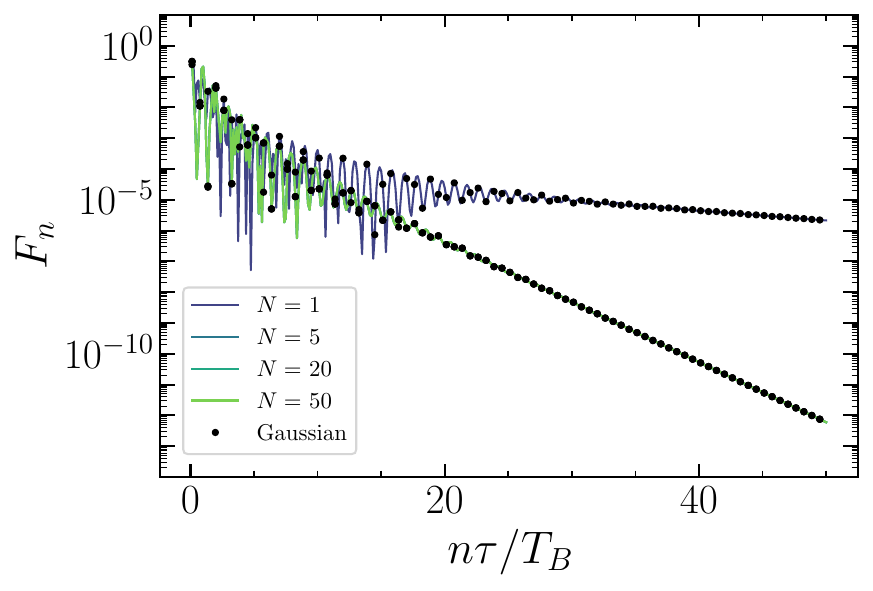}
    \caption{First-detection probability $F_n$ as a function of $n\tau/T_B$, for $h=0.5$, $g=1$, $\tau=T_B/8$, and $N=1,5,20,50$. Lines are obtained from the exact Loschmidt amplitude, Eq.~\eqref{eq:Loc_st}, and dots from the Gaussian-state evolution \eqref{eq:gaussian_loschmidt} on an open chain of $L=1000$ sites (shown every fifth measurement), for the parameters of Fig.~2 of the main text.}
    \label{fig:gaussian_check}
\end{figure}

Each orbital thus evolves with the single-particle propagator, and only $N$ vectors of length $L$
have to be evolved, instead of a many-body state of dimension $\binom{L}{N}$. The overlap of two
Slater determinants is the determinant of the $N\times N$ overlap matrix of their orbitals,
$\braket{u|v}=\det(u^\dagger v)$, so that
\begin{equation}
    \mathcal L_n=\det\big[u^\dagger(0)\,u(n\tau)\big]\,,
    \label{eq:gaussian_loschmidt}
\end{equation}
which we evaluate on an open chain of $L=1000$ sites, with the block of fermions starting at site $L/4$.  In Fig.~\ref{fig:gaussian_check}, we compare the resulting $F_n$ with the one obtained from the exact formula, for the parameters of Fig.~2 of the main text. The two results coincide at all $n$ and for all $N$ shown: their relative difference is at most of order $10^{-7}$, even where $F_n$ is as small as $6\times10^{-13}$, and it is due to the finite numerical precision.

\subsection{Wavefunction after null measurements}
\label{sec:wavefunction}
Figure~4 of the main text requires the state conditioned on all previous outcomes being negative,
\begin{equation}
    \ket{\psi_n}=\frac{[(1-\ket{\psi_M}\bra{\psi_M})e^{-iH\tau}]^n\ket{\psi_0}}{\bigl\|[(1-\ket{\psi_M}\bra{\psi_M})e^{-iH\tau}]^n\ket{\psi_0}\bigr\|}\,,
\end{equation}
which is not encoded in $F_n$. We compute it by exact diagonalization on an open chain of $L$ sites,
in the sector with fixed particle number $N$: we evolve the state over each interval $\tau$, apply the
projector $1-\ket{\psi_M}\bra{\psi_M}$ and renormalize. The chain is long enough that the boundaries
play no role on the time scales considered. The Gaussian-state method of Sec.~\ref{sec:gaussianstates}
cannot be used here for $N>1$: a null measurement maps a Slater determinant $\ket{\psi}$ onto
$\ket{\psi}-\ket{\psi_M}\braket{\psi_M|\psi}$, a superposition of two Slater determinants, which is in
general not a Slater determinant.

For a single particle [Fig.~4(a) of the main text] the sector has dimension $L$: the state is a vector
of $L$ amplitudes, evolved with the single-particle Hamiltonian $\mathcal H$ of
Eq.~\eqref{eq:single_particle_hamiltonian}. We use $L=300$, with the measured site at $j=0$ and the initial site at $j=1$. For $N=3$ [Fig.~4(b) of the main text] we use $L=30$, so that the sector has dimension
$\binom{30}{3}=4060$, starting from fermions on sites $13$, $14$ and $15$, with $h=0.5$,
$\tau=T_B/16$ and $640$ measurements.

\section{Probing times incommensurate with the Bloch period}
\label{sec:irrational}
The exponential decay of $F_n$ derived in Sec.~\ref{sec:generating} requires $\tau$ to be commensurate with the Bloch period $T_B=\pi/h$. Here we consider what happens when $T_B/\tau$ is irrational.

For any $\tau$, the evolution operator $U(\tau)$ has a pure point spectrum, i.e., a complete set of normalizable eigenstates. The return to $\ket{\psi_0}$ is therefore detected with certainty, and the mean number of attempts, $\langle n\rangle=\sum_n nF_n$, equals the number of distinct eigenvalues of $U(\tau)$ on which $\ket{\psi_0}$ has nonzero weight~\cite{grunbaum2013recurrence,Yin2019}. In order to count them, we consider a single particle initially located at the measured site $j=0$. Expanding $\ket{\psi_0}$ on the eigenstates $\ket{\Psi_k}=b_k^\dagger\ket{\emptyset}$ with energy $E_k=2hk$ [see Eq.~\eqref{eq:defbop}], the Loschmidt amplitude at the measurement times is
\begin{equation}
    \mathcal{L}(n\tau)=\sum_{k\in\mathbb{Z}} p_k\, e^{-in\lambda_k}\,,\qquad
    p_k=\lvert\braket{\Psi_k|\psi_0}\rvert^2=J_k^2(\ell)\,,\qquad
    \lambda_k=2\pi k\,\frac{\tau}{T_B}\ \mathrm{mod}\ 2\pi\,.
    \label{eq:discrete_loschmidt}
\end{equation}
Grouping the terms with the same quasi-energy $\lambda$, we obtain
\begin{equation}
    \mathcal{L}(n\tau)=\sum_{\lambda}w_\lambda\, e^{-in\lambda}\,,\qquad
    w_\lambda=\sum_{k:\,\lambda_k=\lambda}p_k\,,
    \label{eq:loschmidt_differentW}
\end{equation}
and $\langle n\rangle$ is the number of nonzero weights $w_\lambda$. Note that $p_k>0$ for all $|k|\geq\ell$, because the first positive zero of $J_k$ is larger than $|k|$~\cite{NIST:DLMF}. We can now distinguish two cases:
\begin{enumerate}
    \item If $T_B/\tau=a/b$ is rational, with $a,b\in\mathbb{N}^+$ coprime, then $\lambda_k=\lambda_{k'}$ whenever $k\equiv k'\pmod a$. There are $a$ distinct quasi-energies, and each of them includes levels with $|k|\geq\ell$, so that all the weights are nonzero. Hence $\langle n\rangle=a$, and $F_n$ decays exponentially. Moreover, since $U(T_B)=\mathbb{1}$, probing at $\tau=bT_B/a$ amounts to applying $U(T_B/a)$ $b$ times: $U(\tau=b T_B/a)=U^b(T_B/a)$. Writing $k=r+sa$, with $r=0,\dots,a-1$ and $s\in\mathbb{Z}$, all the levels with the same $r$ have the same quasi-energy $\lambda_r$, and Eq.~\eqref{eq:loschmidt_differentW} becomes
\begin{equation}
    \mathcal{L}(n\tau)=\sum_{r=0}^{a-1}w_{\lambda_r}\,e^{-in\lambda_r}\,,\qquad
    \lambda_r=2\pi r\,\frac{b}{a}\ \mathrm{mod}\ 2\pi\,,\qquad
    w_{\lambda_r}=\sum_{s\in\mathbb{Z}}p_{r+sa}\,.
    \label{eq:loschmidt_rational}
\end{equation}
    For each $r$, the weight $w_{\lambda_r}$ does not depend on $b$. Since $a$ and $b$ are coprime, the quasi-energies $\lambda_r=2\pi rb/a\ \mathrm{mod}\ 2\pi$ are, for any $b$, the same $a$ values $0,2\pi/a,\dots,2\pi(a-1)/a$. The only difference is that the weight $w_{\lambda_r}$ is associated with the quasi-energy $2\pi r/a$ for $\tau=T_B/a$, and with $2\pi rb/a\ \mathrm{mod}\ 2\pi$ for $\tau=bT_B/a$. For example, for $a=5$ the weight $w_{\lambda_1}$ is associated with $2\pi/5$ if $b=1$, and with $4\pi/5$ if $b=2$.
    This is why the main text considers only unit fractions of $T_B$.
    \item If $T_B/\tau$ is irrational, all the $\lambda_k$ are distinct and infinitely many of them have nonzero weight. Hence $\langle n\rangle=\infty$, and $F_n$ can decay neither exponentially nor as $n^{-2-\epsilon}$ for any $\epsilon>0$, otherwise $\sum_n nF_n$ would converge.
\end{enumerate}
The same argument applies to $N$ particles, for which only the weights $p_k$ change. For instance, for $N\to\infty$, $\mathcal{L}(t)=e^{-\omega_t^2/4}=e^{-\ell^2\sin^2(ht)}$ gives $p_k=e^{-\ell^2/2}I_k(\ell^2/2)>0$ for every $k$, where $I_k$ is the modified Bessel function of the first kind.

\begin{figure}[t]
  \centering
   \includegraphics[width=0.494\columnwidth]{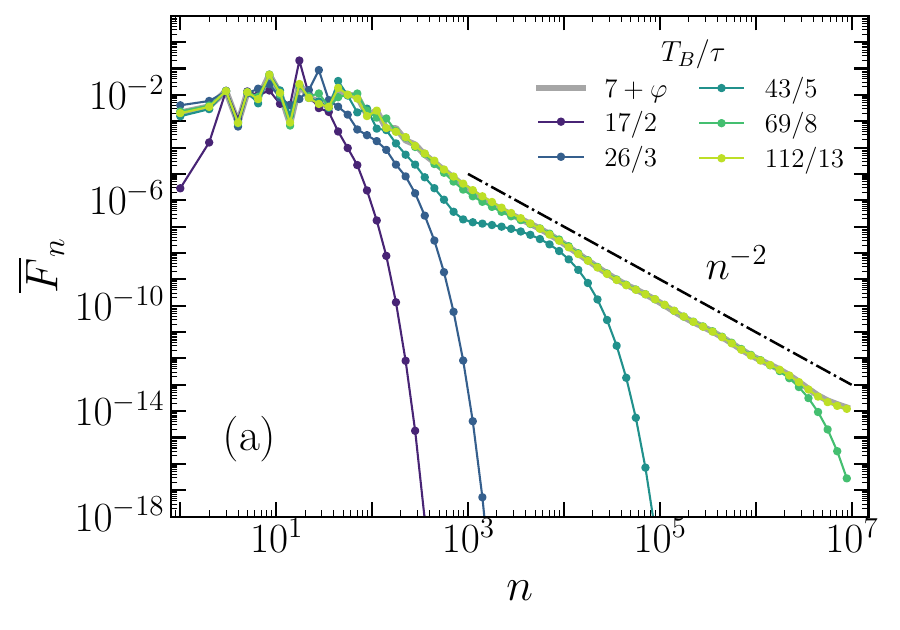} 
   \includegraphics[width=0.49\columnwidth]{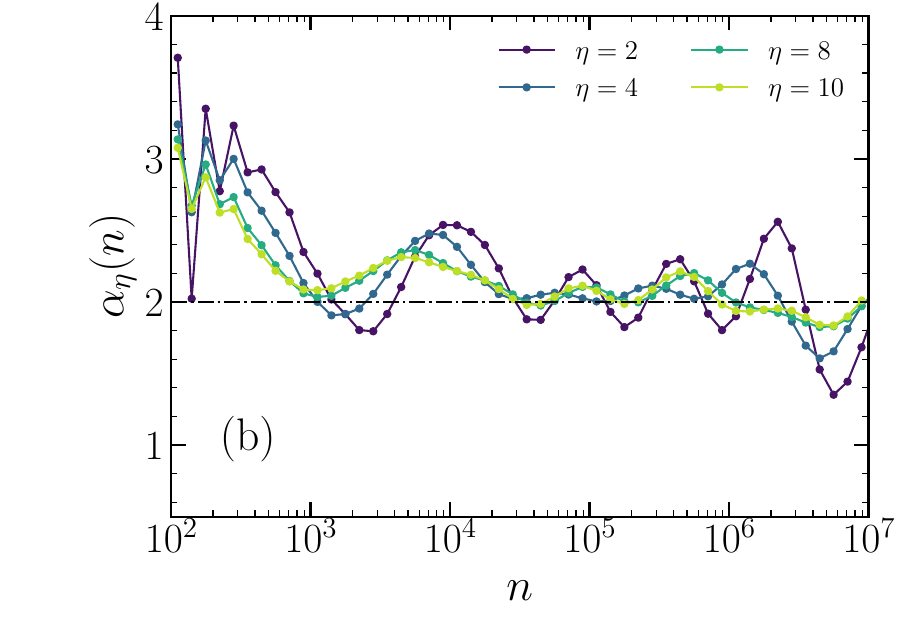} 
 \caption{\textbf{First-detection probability at irrational $T_B/\tau$ and for its rational approximants.} Single particle with $\ell=g/h=25$. (a) $\bar{F}_n$ averaged over windows of $n$ of equal logarithmic width (see text). The thick gray line corresponds to $T_B/\tau=7+\varphi$, with $\varphi$ the golden ratio, and the symbols to the approximants obtained by truncating its continued fraction. The dash-dotted line is a guide to the eye $\propto n^{-2}$. (b) Effective exponent $\alpha_\eta(n)$ in Eq.~\eqref{eq:local_exponent} for $T_B/\tau=7+\varphi$ and $\eta=2,4,8,10$. The dash-dotted line marks $\alpha_\eta=2$. Oscillations of the effective exponent around this value are visible.}
  \label{fig:irrational}
\end{figure}

The two cases are compared in Fig.~\ref{fig:irrational} for $T_B/\tau=7+\varphi$, where $\varphi=(1+\sqrt5)/2$ is the golden ratio, and for the rational numbers $a/b=17/2,\,26/3,\,43/5,\,69/8,\,112/13$ obtained by truncating its continued fraction $7+\varphi=[8;1,1,1,\dots]$. 
Since $F_n$ fluctuates strongly between nearby values of $n$, we plot its average over windows of $n$ of equal width on a logarithmic scale. The windows are $n_i\leq n'<n_{i+1}$, where $n_i$ is the integer closest to $10^{i/10}$, with $i=0,1,2,\dots $ (discarding repeated values), so that there are $10$ points equally spaced in logarithmic scale within each pair of consecutive decades. In each window we define
\begin{equation}
    \overline{F}_n=\frac{1}{n_{i+1}-n_i}\sum_{n'=n_i}^{n_{i+1}-1}F_{n'}\,,\qquad       \log n=  \frac{\log{n_i}+\log{(n_{i+1}-1)}}{2}\,,
    \label{eq:window_average}
\end{equation}
where $n$ is the midpoint of the window on the logarithmic axis, i.e., the geometric mean of its first and last value. This average smooths the fluctuations, but it leaves the exponent of a power law unchanged.
Each approximant eventually departs from the irrational curve and decays exponentially, after a number of attempts that grows rapidly with $a$. Improving the approximation increases $a$: the exponential decay is postponed to larger and larger $n$, while $\langle n\rangle=a$ grows without bound. For irrational $T_B/\tau$ (i.e., with $7+\varphi$ approximated within machine precision) the exponential regime is never reached. As discussed above, in this case $F_n$ cannot decay as $n^{-2-\epsilon}$ for any $\epsilon>0$. In order to estimate the actual power-law exponent, we define the effective exponent
\begin{equation}
    \alpha_\eta(n)=-\frac{\log\left(\overline{F}_{\eta n}/\overline{F}_n\right)}{\log\eta}\,,\qquad \eta>1 \, \, (\mbox{scaling parameter}),
    \label{eq:local_exponent}
\end{equation}
which is constant for a pure power law. As shown in Fig.~\ref{fig:irrational}(b), $\alpha_\eta(n)$ does not converge to a constant in the range considered, but oscillates around a value close to $2$. The oscillations become smaller upon increasing $\eta$, since $\alpha_{\eta^m}(n)$ is the average of $\alpha_\eta$ over the $m$ points $n,\eta n,\dots,\eta^{m-1}n$. This numerical analysis thus indicate that $F_n$ decays only approximately as $n^{-2}$ since oscillations around this value of the decay exponent are present.
\newpage
\putbib[\jobname Notes,biblio]
\end{bibunit}
\end{document}